\documentclass[11pt,letterpaper]{article}
\newcommand{\ProgramGenSourceRoot}{}
\makeatletter
\expandafter\edef\csname input@path\endcsname{{\ProgramGenSourceRoot}}
\makeatother
\usepackage{legox-template}
\makeatletter
\let\pg@oldsect\@sect
\def\@sect#1#2#3#4#5#6[#7]#8{\ifnum#2<4 \pg@oldsect{#1}{#2}{#3}{#4}{\glueexpr#5-\parskip\relax}{#6\if@nobreak\else\parskip\z@\fi\nobreak}[{#7}]{#8}\else\pg@oldsect{#1}{#2}{#3}{#4}{#5}{#6\nobreak}[{#7}]{#8}\fi}
\makeatother
\makeatletter
\renewcommand\paragraph{\@startsection{paragraph}{4}{\z@}{\glueexpr 3.25ex plus 1ex minus .2ex-\parskip\relax}{-1em}{\normalfont\normalsize\bfseries}}
\makeatother
\usepackage{tikz}
\definecolor{pgshade}{HTML}{FAF1F1}
\makeatletter
\AtBeginDocument{%
  \let\programgen@citationlink\NAT@hyper@
  \renewcommand*{\NAT@hyper@}[1]{\mbox{\programgen@citationlink{#1}}}%
}
\makeatother
\graphicspath{{\ProgramGenSourceRoot}}

\usepackage{amsmath,amsfonts,bm}

\def\eqref#1{equation~\ref{#1}}

\def\1{\bm{1}}

\DeclareMathAlphabet{\mathsfit}{\encodingdefault}{\sfdefault}{m}{sl}
\SetMathAlphabet{\mathsfit}{bold}{\encodingdefault}{\sfdefault}{bx}{n}

\usepackage{booktabs}
\usepackage{xspace}
\usepackage{multirow}
\usepackage{makecell}
\usepackage{float}
\usepackage{tabularx}
\usepackage{array}
\usepackage{amssymb}
\usepackage{pifont}
\usepackage{colortbl}
\usepackage{placeins}
\usepackage{flafter}

\newcommand{\programgen}{\textsc{ProgramGen}\xspace}
\newcommand{\pgmodel}{\mbox{\textsc{ProgramGen}-27B}\xspace}
\newcommand{\forwardmode}{\textit{forward mode}\xspace}
\newcommand{\reversemode}{\textit{reverse mode}\xspace}
\newcommand{\Forwardmode}{\textit{Forward mode}\xspace}
\newcommand{\Reversemode}{\textit{Reverse mode}\xspace}
\newcommand{\ForwardMode}{\textit{Forward Mode}\xspace}
\newcommand{\ReverseMode}{\textit{Reverse Mode}\xspace}

\title{ProgramGen: Scalable Environment Construction\\for Long-Horizon Coding Agents}
\renewcommand{\LegoXAuthors}{%
  \LegoXAuthor{Conghao Xiong}{1,2,*}\LegoXAuthorSep \LegoXAuthor{Chaofan Tao}{2,*}\LegoXAuthorSep \LegoXAuthor{Jierun Chen}{2}\LegoXAuthorSep
  \LegoXAuthor{Yuxin Jiang}{2}\LegoXAuthorSep \LegoXAuthor{Ruoyu Wang}{3,2}\LegoXAuthorSep \LegoXAuthor{Sidi Yang}{4,2}\\
  \LegoXAuthor{Xiao-Hui Li}{2}\LegoXAuthorSep \LegoXAuthor{Lifeng Shang}{2}\LegoXAuthorSep \LegoXAuthor{Hao Chen}{4}\LegoXAuthorSep
  \LegoXAuthor{Joseph J. Y. Sung}{5}\LegoXAuthorSep \LegoXAuthor{Haoli Bai}{2,\dagger}\LegoXAuthorSep \LegoXAuthor{Irwin King}{1}}
\renewcommand{\LegoXAffiliations}{%
  $^{1}$The Chinese University of Hong Kong\LegoXAuthorSep $^{2}$Huawei Technologies Ltd.\LegoXAuthorSep $^{3}$Nanyang Technological University\\
  $^{4}$The Hong Kong University of Science and Technology\\
  $^{5}$Lee Kong Chian School of Medicine, Nanyang Technological University\\
  $^{*}$Equal contribution\LegoXAuthorSep $^{\dagger}$Corresponding author\LegoXAuthorSep Email: \texttt{chxiong@link.cuhk.edu.hk}, \texttt{baihaoli@huawei.com}}
\renewcommand{\LegoXLinks}{%
  \footnotesize
  \LegoXLinkIcon{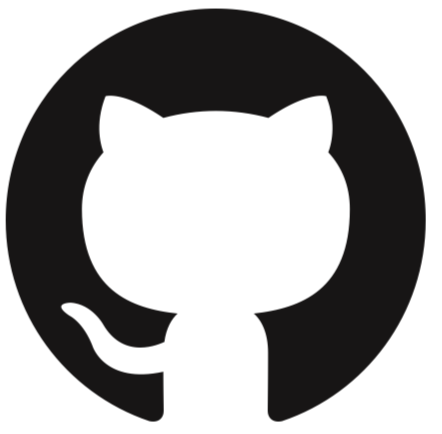}\hspace{0.35em}%
  \href{https://github.com/LegoX/ProgramGen}{\texttt{github.com/LegoX/ProgramGen}}\hspace{1.6em}%
  \LegoXLinkIcon{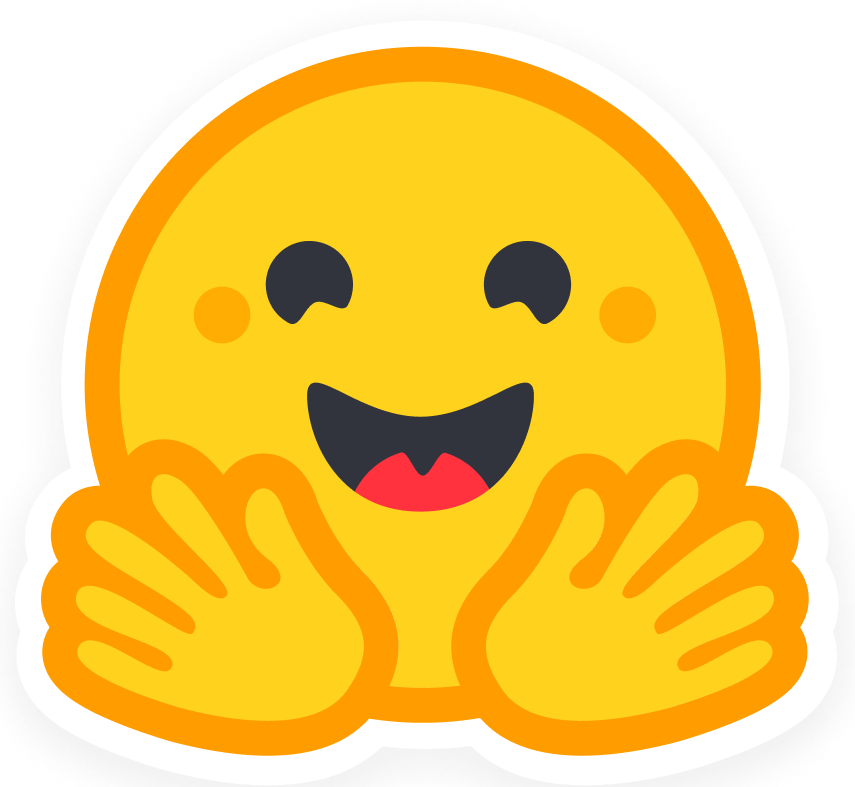}\hspace{0.35em}%
  \href{https://huggingface.co/collections/Lego-X/programgen}{\texttt{huggingface.co/collections/Lego-X/programgen}}}
\hypersetup{%
  pdftitle={ProgramGen: Scalable Environment Construction for Long-Horizon Coding Agents},
  pdfauthor={Conghao Xiong, Chaofan Tao, Jierun Chen, Yuxin Jiang, Ruoyu Wang, Sidi Yang, Xiao-Hui Li, Lifeng Shang, Hao Chen, Joseph J. Y. Sung, Haoli Bai, Irwin King}}

\begin{document}

\maketitle

\begin{abstract}
Coding agents are moving from issue-level fixes to long-horizon development, but training environments with real-project complexity, clear goals, runnable workspaces, and reliable evaluation remain scarce.
We introduce \programgen, a scalable and efficient pipeline that turns real repositories into such environments, where coding agents learn forward and reverse engineering.
In \forwardmode, the agent implements a repository from a specification, and the repository tests grade the result.
In \reversemode, the agent reimplements a reference program without seeing the source code, and tests generated by the proposed pipeline grade the result.
\programgen constructs both modes in three steps: building the repository, generating the task, and validating the result. To keep the cost low, \programgen regenerates only the parts of a task that fail validation and uses rule-based programs to install dependencies, extract interfaces, and run the checks.
Empirically, we show that with merely 2,585 trajectories, the mean pass rates of Qwen3.8-27B can be effectively boosted, i.e., $39.3\% \rightarrow 46.6\%$ on NL2Repo and $48.0\% \rightarrow 61.0\%$ on ProgramBench, respectively. 
The model also exhibits good generalization on SWE-related benchmarks, e.g., $41.6\% \rightarrow 60.2\%$ on DeepSWE, $60.7\% \rightarrow 70.8\%$ on Terminal-Bench 2.1, and $76.5\% \rightarrow 84.3\%$ on SWE-bench Pro V2 Hard. 
We open source the tasks, trajectories, model, and code for community research.
\end{abstract}

{\setlength{\intextsep}{4pt}%
\begin{figure}[H]
    \centering
    \setlength{\abovecaptionskip}{3pt}\setlength{\belowcaptionskip}{0pt}%
    \includegraphics[width=\linewidth]{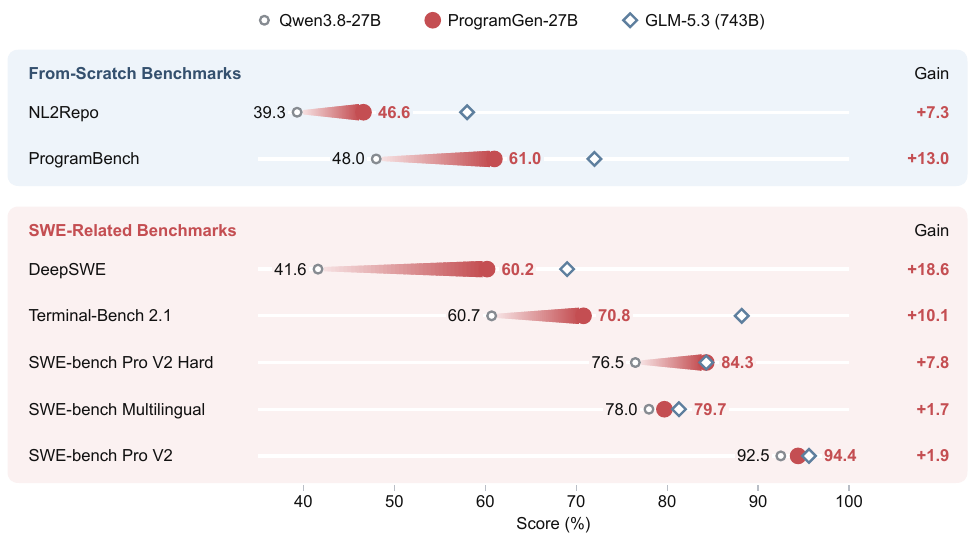}
    \caption{The performance gain of \programgen trajectories by SFT training of Qwen3.8-27B.}
    \label{fig:scale}
\end{figure}}

\setlength{\parskip}{.5pc}
\makeatletter\let\pg@oldssect\@ssect\def\@ssect#1#2#3#4#5{\pg@oldssect{#1}{#2}{#3}{#4\if@nobreak\else\parskip\z@\fi}{#5}}\makeatother
\makeatletter\g@addto@macro\@listI{\advance\topsep-\parskip}\g@addto@macro\@listi{\advance\topsep-\parskip}\g@addto@macro\@listii{\advance\topsep-\parskip}\makeatother
\section{Introduction}
\label{sec:introduction}

Early code benchmarks evaluated functions and single-file programs~\citep{chen2021evaluating,jain2024livecodebench}. Repository-level benchmarks now evaluate bug fixes and feature implementation~\citep{openai2024sweverified,deng2025swebenchpro,huang2026deepswe}. Developing software from scratch extends this work over a longer horizon: agents must choose an architecture, coordinate components, and sustain implementation and debugging. Many training environments target issue-level changes~\citep{pan2024swegym,yang2025swesmith}, and verifiable from-scratch environments remain scarce. A repository supplies both the software to reconstruct and evidence for grading the result. Turning a repository into a training task requires clear implementation goals, a runnable workspace, and a hidden verifier that evaluates an independent implementation without exposing the original source. Even repository history can reveal a solution~\citep{kahn2025swebenchleak}.

Frameworks such as SWE-agent~\citep{sweagent} and OpenHands~\citep{openhands} let agents act in such environments, and recent pipelines construct the environments. DeNovoSWE~\citep{zhao2026denovoswe} constructs tasks for rebuilding repositories from specifications, while MindForge~\citep{chen2026mindforge} and ProgramGym~\citep{yang2026programgym} target reference-guided reproduction. Each of these pipelines covers only one setting, and the two kinds of tasks have rarely been compared or combined as training data. This leaves a question open: \emph{can one pipeline construct verifiable long-horizon environments of both kinds from real repositories at scale and at low cost, and does training in them improve agents beyond these tasks}?

We introduce \programgen, a scalable and efficient pipeline that turns real repositories into verifiable training environments for long-horizon coding agents. \programgen builds both kinds of tasks: 
\begin{itemize}
    \item \textbf{\Forwardmode}: The agent implements a repository from a specification. \programgen keeps the repository tests hidden as the verifier and writes a specification of what these tests check. A rule-based check confirms that the specification names every interface the tests call. The agent receives the specification, a project skeleton, and the dependencies, but neither the source code nor the tests.
    \item \textbf{\Reversemode}: The agent reimplements a program without seeing its source code. It receives usage documentation and an interface to the reference program, which runs in a separate container (Appendix~\ref{app:reference-inspection}), and can run the program on any input and see the output and exit code. Each hidden behavioral test must pass repeated reference runs and reject several simple dummy programs.
\end{itemize}

\begin{figure}[t]
    \centering
    \begin{minipage}[b]{0.4715\linewidth}\centering\includegraphics[width=\linewidth]{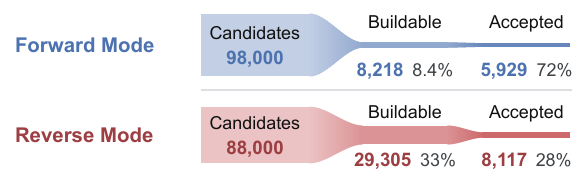}\par\makebox[\linewidth][c]{\small (a) Candidates to environments}\end{minipage}\hspace{0.0114\linewidth}\begin{minipage}[b]{0.2144\linewidth}\centering\includegraphics[width=\linewidth]{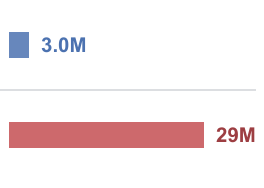}\par\makebox[\linewidth][c]{\small (b) Tokens per environment}\end{minipage}\hspace{0.0710\linewidth}\begin{minipage}[b]{0.1572\linewidth}\centering\includegraphics[width=\linewidth]{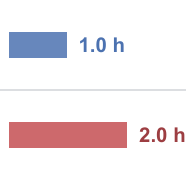}\par\makebox[\linewidth][c]{\small (c) Time per environment}\end{minipage}\hfill
    \caption{Yield and cost of construction. (a) Candidates that were processed, built, and accepted; each percentage is the share of the previous stage. (b) Synthesis tokens per accepted environment, rejected candidates included. (c) Time per accepted environment, its own attempts included.}
    \label{fig:cost}
\end{figure}

\programgen reduces the model tokens and time spent on construction in three ways. First, both modes build a runnable environment before synthesis, and a repository that fails to build never reaches the synthesis stage, which saves tokens and time. Second, \programgen checks that the reference is isolated and runs the verifier offline on the reference and on dummy submissions. A failed check triggers bounded repair of the failed part only, which avoids regenerating validated parts. Third, agents only repair setup failures and draft the specifications and tests, while rule-based programs extract interfaces, install dependencies, and run the acceptance checks. Figure~\ref{fig:cost} reports the yield and cost of each mode.

A teacher agent solves accepted environments, and its trajectories serve as fine-tuning data. As Figure~\ref{fig:scale} shows, Qwen3.8-27B~\citep{qwen38} fine-tuned on \programgen teacher trajectories improves on NL2Repo~\citep{ding2025nl2repo} and ProgramBench~\citep{yang2026programbench}, and also on SWE-related benchmarks such as DeepSWE~\citep{huang2026deepswe} and Terminal-Bench~2.1~\citep{merrill2026terminalbench} (Table~\ref{tab:main_results}).

Our contributions are:
\begin{itemize}
    \item We propose \programgen, a pipeline that builds verifiable long-horizon environments from real repositories at scale. \Forwardmode derives a specification from repository tests, and \reversemode generates behavioral tests from a reference program. Cost stays low: builds are verified before synthesis, repair rewrites only failed specifications or tests, and rule-based programs extract the interfaces.
    \item We release the pipeline, 6,122 environments, 2,585 trajectories, and \pgmodel, Qwen3.8-27B fine-tuned on those trajectories. It raises mean test pass rates by 7.3 points on NL2Repo and 13.0 on ProgramBench and, though trained only on from-scratch tasks, resolve rates by 18.6 on DeepSWE, 10.1 on Terminal-Bench~2.1, and 1.9 and 7.8 on SWE-bench Pro V2 and its Hard subset.
    \item We show that the two modes provide complementary supervision: with 1,000 trajectories, \reversemode is stronger on ProgramBench (61.6\% against 55.0\%) and \forwardmode on NL2Repo (42.6\% against 40.2\%), while an equal mixture reaches 47.9\% on NL2Repo, above either mode alone.
\end{itemize}

\section{Related Work}
\label{sec:related}

\subsection{From File-level Code Generation to Long-Horizon Software Tasks}

Coding benchmarks now range from single-file code generation to long-horizon software development. LiveCodeBench~\citep{jain2024livecodebench} tests functions and standalone programs on algorithmic contest problems. SWE-bench Verified~\citep{openai2024sweverified} and SWE-bench Pro~\citep{deng2025swebenchpro} evaluate changes to existing codebases, while DeepSWE~\citep{huang2026deepswe} adds original engineering tasks that require substantial implementation work. Terminal-Bench~\citep{merrill2026terminalbench} extends evaluation to terminal workflows, and Terminal-Bench-Science~\citep{dillmann2026terminalbenchscience} to scientific computing. FrontierSWE~\citep{proximal2026frontierswe} and SWE-Marathon~\citep{desai2026swemarathon} test sustained work on demanding projects, and FrontierCode~\citep{cognition2026frontiercode} asks whether agent changes meet maintainer standards for merging. For building software from scratch, NL2Repo~\citep{ding2025nl2repo} supplies natural-language specifications, whereas ProgramBench~\citep{yang2026programbench} lets agents query a reference program. \programgen constructs training tasks for both forms of reconstruction in one pipeline.

\begin{table}[t]
\centering
\begingroup
\fontsize{9.5}{11.5}\selectfont
\setlength{\tabcolsep}{1.4pt}
\renewcommand{\arraystretch}{1.15}
\definecolor{cmpgreen}{HTML}{498F00}
\definecolor{cmpred}{HTML}{DC2C00}
\definecolor{cmpgrey}{HTML}{5A5A5A}
\newcommand{\cmpyes}{\textcolor{cmpgreen}{\ding{51}}}
\newcommand{\cmpno}{\textcolor{cmpred}{\ding{55}}}
\definecolor{cmpamber}{HTML}{D98E04}
\newcommand{\cmppartial}{\textcolor{cmpamber}{\tikz[baseline=-0.62ex]{\draw[line width=0.45pt] (0,0) circle (0.3em);\fill (0,0.3em) arc (90:270:0.3em) -- cycle;}}}
\newcommand{\cmpna}{\textcolor{cmpgrey}{--}}
\newcommand{\cmpreversesupport}{\ensuremath{\mbox{\cmpyes}^{\mathrm{R}}}}
\begin{tabularx}{\linewidth}{@{\extracolsep{0pt plus 1pt}}
>{\raggedright\arraybackslash}p{0.19\linewidth}
>{\hsize=.75\hsize\linewidth=\hsize\centering\arraybackslash}X
>{\hsize=1.36\hsize\linewidth=\hsize\centering\arraybackslash}X
>{\hsize=.73\hsize\linewidth=\hsize\centering\arraybackslash}X
>{\hsize=1.00\hsize\linewidth=\hsize\centering\arraybackslash}X
>{\hsize=1.20\hsize\linewidth=\hsize\centering\arraybackslash}X
>{\hsize=.96\hsize\linewidth=\hsize\centering\arraybackslash}X
>{\hsize=.88\hsize\linewidth=\hsize\centering\arraybackslash}X
>{\hsize=1.12\hsize\linewidth=\hsize\centering\arraybackslash}X@{}}
\toprule
& \multicolumn{1}{c}{\makecell{Task\\coverage}} & \multicolumn{4}{c}{Task quality} & \multicolumn{2}{c}{Anti-cheating} & \multicolumn{1}{c}{Validation} \\
\cmidrule(lr){2-2}\cmidrule(lr){3-6}\cmidrule(lr){7-8}\cmidrule(lr){9-9}
\textbf{Pipeline}
& \makecell{Multiple\\Task\\Modes}
& \makecell{Incorrect-\\Implementation\\Checks}
& \makecell{Rerun\\Stability}
& \makecell{Rule-Based\\Acceptance}
& \makecell{Minimum\\Verifier\\Requirements}
& \makecell{Automated\\Isolation\\Checks}
& \makecell{Restricted\\Reference\\Access}
& \makecell{Validation\\before Final\\Release} \\
\midrule
\multicolumn{9}{@{}l}{\textit{Incremental SWE Tasks}} \\
SWE-rebench~\citeyearpar{badertdinov2025swerebench}
& \cmpno & \cmppartial & \cmpyes & \cmpyes & \cmppartial & \cmpno & \cmpna & \cmppartial \\
SWE-Lego~\citeyearpar{tao2026swelego}
& \cmpno & \cmppartial & \cmppartial & \cmpyes & \cmppartial & \cmppartial & \cmpna & \cmppartial \\
SWE-gen~\citeyearpar{desai2026swegen}
& \cmpno & \cmppartial & \cmpno & \cmpyes & \cmppartial & \cmppartial & \cmpna & \cmppartial \\
\midrule
\multicolumn{9}{@{}l}{\textit{Software Reconstruction}} \\
ProgramGym~\citeyearpar{yang2026programgym}
& \cmpno & \cmppartial & \cmpyes & \cmpyes & \cmpyes & \cmppartial & \cmppartial & \cmppartial \\
DeNovoSWE~\citeyearpar{zhao2026denovoswe}
& \cmpno & \cmpno & \cmpno & \cmppartial & \cmpyes & \cmppartial & \cmpna & \cmppartial \\
RepoFactory~\citeyearpar{tian2026repofactory}
& \cmpno & \cmppartial & \cmpno & \cmpyes & \cmpyes & \cmppartial & \cmpna & \cmppartial \\
MindForge~\citeyearpar{chen2026mindforge}
& \cmpno & \cmpno & \cmppartial & \cmppartial & \cmpno & \cmpyes & \cmpno & \cmppartial \\
\midrule
\multicolumn{9}{@{}l}{\textit{Multi-Mode Pipelines}} \\
Repo2RLEnv~\citeyearpar{repo2rlenv2026}
& \cmpyes & \cmppartial & \cmpno & \cmppartial & \cmppartial & \cmppartial & \cmpno & \cmppartial \\
\rowcolor{pgshade}
\textbf{\programgen}
& \cmpyes & \cmpreversesupport & \mbox{\cmppartial\textsuperscript{F}\,\cmpreversesupport} & \cmpyes & \cmpyes & \cmpyes & \cmpreversesupport & \cmpyes \\
\bottomrule
\end{tabularx}
\begingroup
\let\normalsize\footnotesize
\setlength{\abovecaptionskip}{6pt}
\caption[Comparison of coding-task construction pipelines.]{Comparison of coding-task construction pipelines on eight criteria. \cmpyes: full support. \cmppartial: partial support. \cmpno: no documented support. \cmpna: not applicable, because the tasks have no reference program for the agent. For rerun stability, both \forwardmode (F) runs must meet the score threshold and each retained \reversemode (R) test must pass twice. \textsuperscript{R} elsewhere denotes support specific to \reversemode; \forwardmode checks a single empty implementation and gives the agent no reference program to query.}
\label{tab:comparison-pipelines}
\endgroup
\endgroup
\end{table}

\subsection{Task Construction Pipelines for Coding Agents}

SWE-rebench~\citep{badertdinov2025swerebench} and SWE-gen~\citep{desai2026swegen} build repair tasks from pull requests, and SWE-Lego~\citep{tao2026swelego} further injects synthetic bugs. R2E-Gym~\citep{jain2025r2egym} also targets incremental repair, while Repo2RLEnv~\citep{repo2rlenv2026} spans multiple task settings. For reconstruction, DeNovoSWE~\citep{zhao2026denovoswe} grounds specifications in repository tests. RepoFactory~\citep{tian2026repofactory} constructs NL2Repo-style tasks by jointly revising the specification, reference implementation, and tests; its revisions increase function interdependence or implementation scope (code size and dependency breadth) while preserving full reward for the reference and zero reward for the unchanged starting workspace. MindForge~\citep{chen2026mindforge} and ProgramGym~\citep{yang2026programgym} build tasks from reference programs, and ProgramDistill~\citep{kim2026programdistill} targets interactive web applications. Table~\ref{tab:comparison-pipelines} compares \programgen with eight of them on eight criteria, and Appendix~\ref{app:comparison} gives the evidence for each entry. ProgramGym reruns each retained test on the reference, and the test must reject a dummy program. In both modes, \programgen checks that the agent is isolated and replays the final verifier offline for every accepted task. In \reversemode, each retained test must also reject all eight fixed dummy programs.

\subsection{The Training of Coding Agents}

Agents learn from recorded trajectories and feedback in executable environments~\citep{chen2023fireact,zeng2024agenttuning,xi2406agentgym,su2025learnbyinteract}. SWE-Lego~\citep{tao2026swelego} investigates the role of data composition in supervised fine-tuning. Terminal-Lego~\citep{yang2026terminallego} examines inspection, action, and verification within trajectories, while SWE-Review~\citep{wang2026swereview} explores learning from structured review feedback and iterative revision. For reinforcement learning, verl~\citep{sheng2024hybridflow} and slime~\citep{slime2025} collect rollouts from agents on tasks and update their policies, while LEGO-RL~\citep{du2026legorl} and HarborRL~\citep{harborrl2026} connect the training loop to the agent harnesses and the task environments. \programgen provides tasks, environments, and verifiers for collecting such interactions and rewards. Our experiments use supervised fine-tuning to examine what each reconstruction mode teaches, how combining their trajectories affects learning, and whether the learned capabilities transfer to engineering tasks in existing repositories and to terminal tasks.

\section{Method}
\label{sec:method}

\begin{figure}[t]
    \centering
    \includegraphics[width=\linewidth]{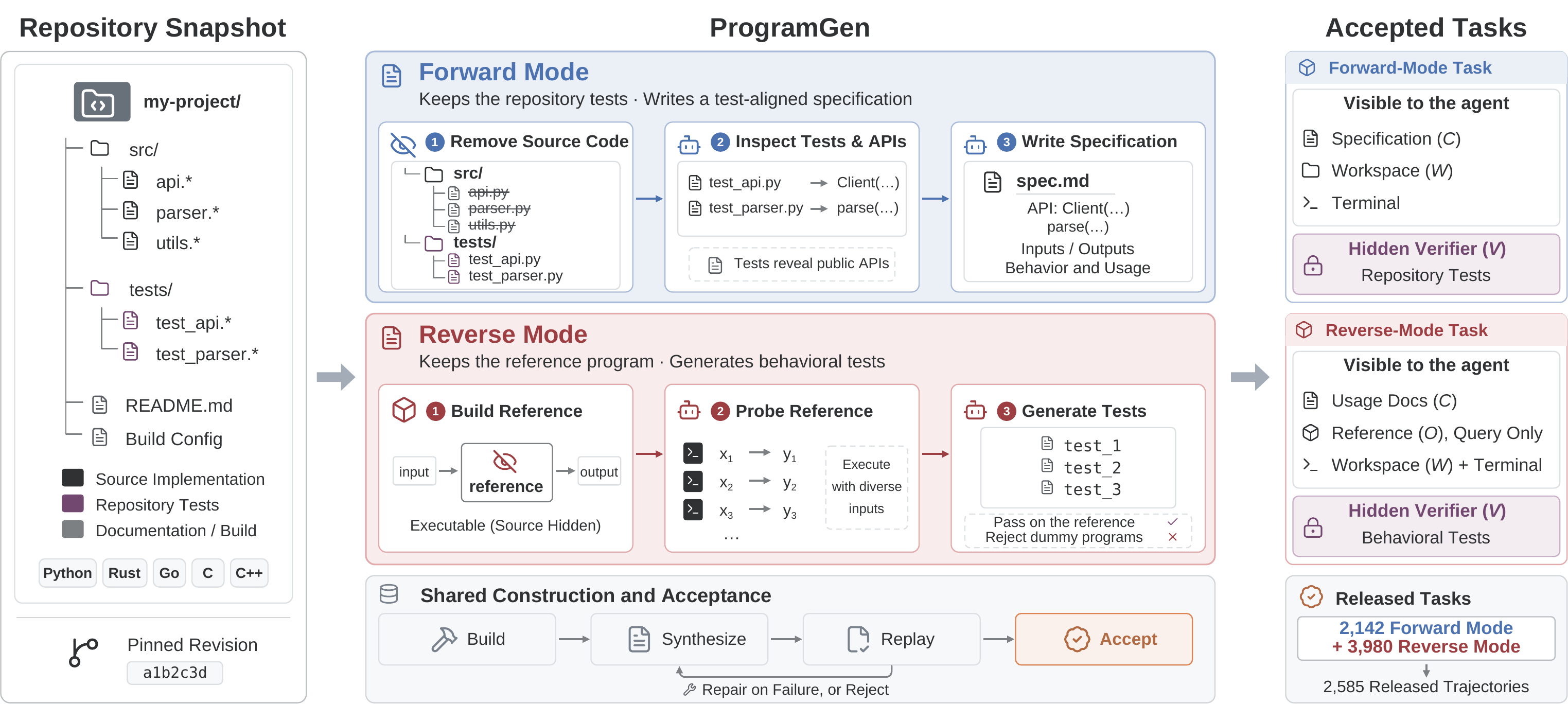}
    \caption{Overview of \programgen. From a repository snapshot, each mode builds the task materials in three steps and yields a task $\mathcal{E}=(W,C,V,O)$. \Forwardmode keeps the repository tests as the hidden verifier $V$ and writes the specification $C$; \reversemode provides query-only access to the reference program $O$ and generates the tests of $V$. Both modes share the build, synthesis, replay, and acceptance steps.}
    \label{fig:programgen}
\end{figure}

\subsection{Overview}

From a repository snapshot, \programgen constructs a task $\mathcal{E}=(W,C,V,O)$ (Figure~\ref{fig:programgen}). It comprises a starting workspace $W$, instructions $C$, a hidden executable verifier $V$, and an optional query-only reference program $O$. Construction agents can inspect the original repository, whereas the agent that solves the task receives only the instructions, starting files, and dependencies. The reference source and the tests remain hidden. In \forwardmode, repository tests supply $V$ and guide the specification $C$. In \reversemode, the agent can query the reference program $O$, whose behavior guides the construction of $V$. Each mode sets acceptance criteria for the artifacts it inherits or generates. For example, one \forwardmode task is to reconstruct the ItsDangerous signing and serialization APIs from a specification, and one \reversemode task is to reproduce the type-declaration output of typeshare for Rust inputs by querying it.

\paragraph{Build before task synthesis.}
The production run processed 98,000 GitHub repositories in \forwardmode and 88,000 in \reversemode. Repository metadata and tree features determine processing order without affecting acceptance (Appendix~\ref{app:programgen-relevance}). Before synthesis, \programgen pins each candidate to a revision and establishes a runnable test environment or reference executable. Setup repairs use deterministic rules and bounded agent assistance, with success checked by execution. Later stages pass their artifacts and validation feedback to a shared repair loop. Candidates that exhaust their repair budget are rejected (Section~\ref{sec:method-efficiency}). Because acceptance is independent of teacher rollouts, tasks can be reused across models and training runs.

\subsection{Forward Mode}
\label{sec:method-programgendoc}

The original tests and fixtures form $V$. \programgen keeps a repository only if at least 20 tests run and the reference passes at least 90\% of them. For Python, the tests must also cover at least 50\% of source lines. Following test-aligned documentation~\citep{zhao2026denovoswe}, Python execution traces and static analysis identify the interfaces and components exercised by the tests. A construction agent groups these into capabilities, one per unit of user-visible functionality, and describes the behavior, usage, and interactions of each. A critic checks each draft against the repository and guides revision. A rule-based program extracts the import paths, signatures, constructors, and attributes that the specification must state. The specification includes an overview, environment and structure, an API guide per tested component, and capability notes.

The specification must have at least 600 words and cover the required APIs and components. Checks recompute interface coverage and screen the text for copied implementation fragments; they align the specification with what the tests exercise. The agent that solves the task receives the specification, a project skeleton, and the dependencies, while the tests and the reference implementation remain private.

\subsection{Reverse Mode}
\label{sec:method-programgenexec}

\paragraph{Queryable reference.}
The agent infers behavior from usage documentation, sample assets, and reference queries~\citep{yang2026programbench,chen2026mindforge}. Because the teacher at that time tried to inspect the reference itself in 41.1\% of the trajectories of our earliest exploration (Appendix~\ref{app:reference-inspection}), we hardened the isolation. For tasks packaged for the Harbor framework, \programgen places the reference in a separate restricted container. The reference must be a command-line program. The agent receives only a socket client. With this client, the agent can run the reference on any arguments and input and see the output and exit code. The reference reads and writes files in the shared workspace, and the rest of its filesystem stays private. The agent must build an independent replacement without copying or delegating to the reference.

\paragraph{Generate, execute, repair.}
A construction agent inspects the repository, probes the reference, and writes tests for observable behavior such as argument handling, input/output, configuration, and errors. Each test must pass two reference runs to screen for nondeterminism, satisfy assertion checks, and reject all eight fixed dummy programs, including empty-output and input-echoing programs (Appendix~\ref{app:scoring}). Failing, unstable, or trivial tests are excluded from scoring, and the reasons guide revision over up to four rounds. Acceptance requires at least 200 active tests across at least eight behavior categories.

\subsection{Acceptance Checks}
\label{sec:method-validation}

Before acceptance, each task is replayed in fresh offline containers with the verifier that agents will face. First, the reference implementation is graded twice; both runs must complete, with a score of at least 0.90 in \forwardmode and 1 in \reversemode. Second, a dummy submission must fail. In \forwardmode, this is an empty implementation, which may still pass a few tests and must score below 0.90. In \reversemode, it is a dummy program, which must score below 1, and a submission that copies the reference is rejected. The score is the number of tests passed divided by the number of tests fixed at construction, recomputed from the raw test output. A test that does not run counts as failed, and skipping tests therefore cannot raise a score. If a \forwardmode run reports more results than expected, the divisor is the number of results (Appendix~\ref{app:scoring}).

Isolation checks verify that the workspace and image contain no original source, hidden tests, repository history, or installed copy of the target package. In \reversemode, the query service must return the same results as direct execution of the reference. Reused artifacts must match their recorded hashes, and evaluation repositories and benchmark tests never enter construction. \programgen exports each task as a Harbor package with instructions, runtime configuration, and the hidden verifier.

\subsection{Construction Cost}
\label{sec:method-efficiency}

Agents draft and repair task materials, while rule-based programs extract interfaces, resolve prerequisites, and run every check. Three design choices reduce the cost of construction under the same acceptance criteria. First, the pipeline checks buildability before synthesis and caps repair attempts and execution time to limit agent calls on failing candidates. Second, after failure or interruption, the next attempt uses validation feedback and existing artifacts to resume at the unfinished stage. Resumed runs skip completed tasks after verifying their identity, inputs, and acceptance. Third, candidates run in parallel under a shared concurrency limit, and a failed candidate is logged without stopping the rest of the batch. Section~\ref{sec:env-characteristics} reports the time and the synthesis tokens that \programgen spends on each accepted environment.

\begin{figure}[t]
    \centering
    \begin{minipage}[b]{0.3931\linewidth}\centering\includegraphics[width=\linewidth]{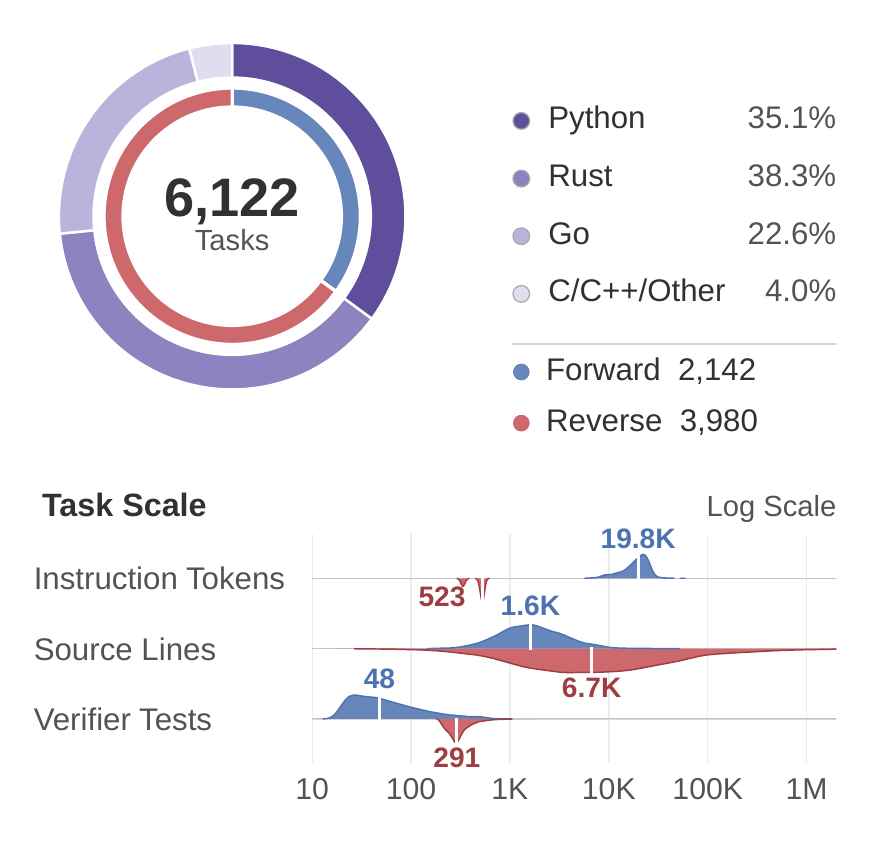}\par\makebox[\linewidth][c]{\small (a) Released tasks}\end{minipage}\begin{minipage}[b]{0.3186\linewidth}\centering\includegraphics[width=\linewidth]{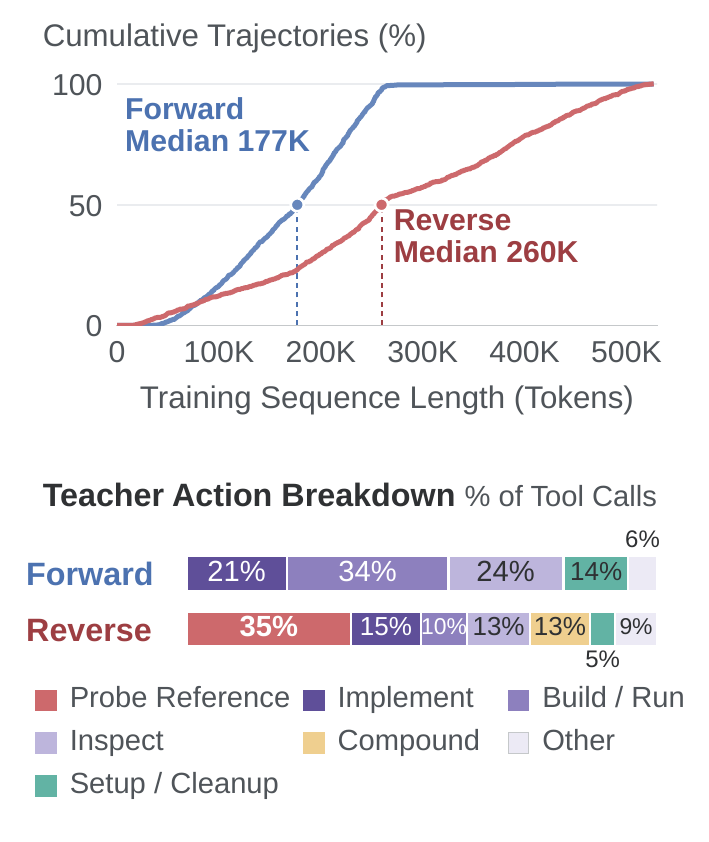}\par\makebox[\linewidth][c]{\small (b) Released trajectories}\end{minipage}\begin{minipage}[b]{0.2883\linewidth}\centering\includegraphics[width=\linewidth]{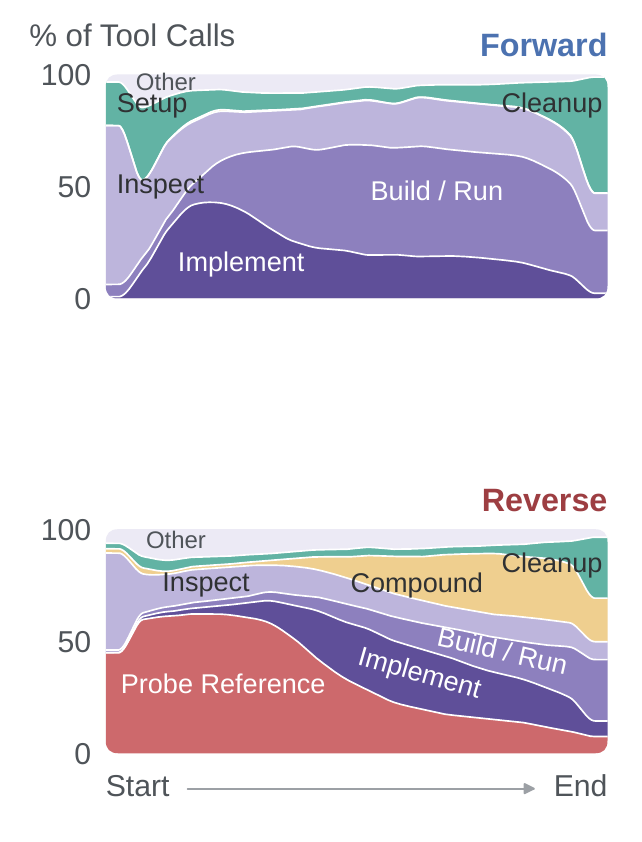}\par\makebox[\linewidth][c]{\small (c) Actions along a trajectory}\end{minipage}
    \caption{(a) The released \programgen environments by language, mode, and scale, with medians labelled. (b) Lengths and tool calls of the released teacher trajectories. (c) Shares of the kinds of tool calls along trajectories cut into twenty equal parts. Compound covers calls that combine two kinds of action, including comparisons with the reference program and the scripts written for such comparisons; Setup / Cleanup covers environment setup, file removal, commits, and the final submission.}
    \label{fig:programgen_overview}
\end{figure}

\subsection{Trajectory Collection and Training}
\label{sec:method-trajectories}
\label{sec:method-sft}

For the scaling series, the teacher is DeepSeek-V4.1-Flash~\citep{deepseekai2026deepseekv41flash}; the main run uses its update DeepSeek-V4.1-Flash-1017. Both use OpenHands SDK 1.33~\citep{wang2025openhandsdk} with a 512K-token context window, up to 500 steps, temperature 0.7, and high reasoning effort. Network access is limited to the model gateway. Per environment, we retain one trajectory that ends with a submission by the agent, with a verifier score and a complete record. A trajectory audit flags attempts to recover the implementation from bytecode, packages, or history, to read, copy, or instrument the reference, to read hidden tests, or to fetch data online. We drop runs with infrastructure failures or confirmed source, reference, or hidden-test violations. Turns with malformed tool use, prohibited attempts, or repeated nonproductive errors stay in context with zero loss weight. Informative failures, such as compile errors the agent then diagnoses, retain supervision.

Corpora that mix the two modes take equal numbers of trajectories from each mode. Partial successes remain eligible because even strong teachers rarely pass every test of a large repository. The Qwen3.8-27B scaling series keeps trajectories that score in the upper half of their repository-size bin and at least 0.6, and the main run uses a single threshold (score $>0.9$) across tasks (Appendix~\ref{app:corpora}). For full-parameter supervised fine-tuning (SFT), YaRN position scaling~\citep{peng2024yarn} doubles the native context window from 262,144 to 524,288 tokens, which keeps each trajectory whole within a single context. Only the unmasked assistant tokens, including the reasoning tokens and the tool calls, receive supervision.

\section{Experiments}
\label{sec:experiments}

\subsection{Environment Statistics and Quality}
\label{sec:env-characteristics}
\paragraph{Released environments.}
We release 6,122 of the accepted environments, 2,142 in \forwardmode and 3,980 in \reversemode (Figure~\ref{fig:programgen_overview}a); Table~\ref{tab:environment-statistics} in Appendix~\ref{app:funnel} gives their statistics. \Forwardmode tasks are Python projects with a median of 1.6K source lines, whereas \reversemode covers larger compiled-language programs with a median of 6.7K. Instructions have a median of 19.8K tokens in \forwardmode, where they carry the specification, and 523 in \reversemode. The \forwardmode verifiers retain a median of 48 tests and cover a median of 89.8\% of source lines. The \reversemode verifiers retain a median of 291 behavioral tests.

\begin{figure}[t]
    \centering
    \includegraphics[width=0.9162\linewidth]{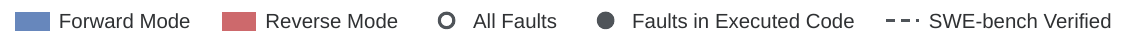}\par
    \begin{minipage}[b]{0.2853\linewidth}\centering\includegraphics[width=\linewidth]{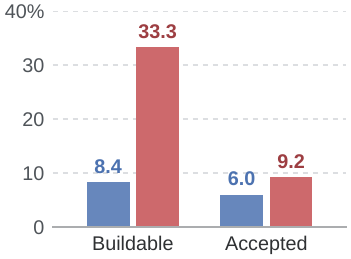}\par{\small (a) Construction yield}\end{minipage}\hfill\begin{minipage}[b]{0.3541\linewidth}\centering\includegraphics[width=\linewidth]{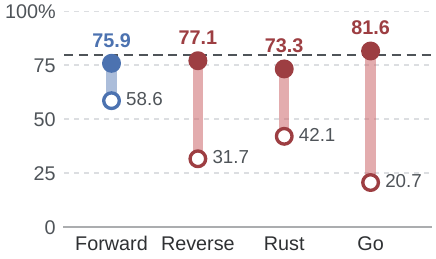}\par{\small (b) Injected faults detected}\end{minipage}\hfill\begin{minipage}[b]{0.2944\linewidth}\centering\includegraphics[width=\linewidth]{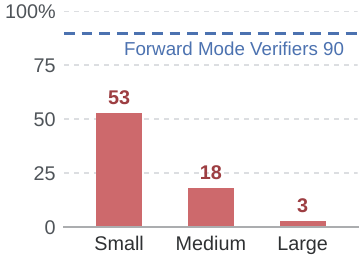}\par{\small (c) Reverse test coverage}\end{minipage}
    \caption{Environment quality. (a) Share of the processed candidates that are buildable and that are accepted. (b) Detection among all scored mutants and among those in executed code. The \reversemode executed-code rate and language breakdown use 75 traced Go and Rust tasks. The dashed line is detection in functions changed by SWE-bench Verified patches. (c) Median line coverage by program-size third for the 54 traced \reversemode tasks with coverage measurements; the dashed line is the \forwardmode median.}
    \label{fig:quality}
\end{figure}

\paragraph{Construction yield.}
Across the full production run, \programgen accepted 6.0\% of 98,000 \forwardmode candidates and 9.2\% of 88,000 \reversemode candidates (Figures~\ref{fig:cost} and~\ref{fig:quality}a). Most of the filtering occurs at the build stage. In \forwardmode, 42\% of candidates declare no runnable test suite. In \reversemode, 40\% fail to build. Synthesis then accepts 72\% of the buildable \forwardmode candidates but only 28\% of those in \reversemode, where the main reason for rejection is that fewer than 200 behavioral tests survive validation. Table~\ref{tab:funnel} in Appendix~\ref{app:funnel} lists the rejection reasons at each stage.

\paragraph{Construction cost.}
With its own failed attempts included, an accepted environment takes about 1.0 hour and 1.9M synthesis tokens in \forwardmode and 2.0 hours and 7.3M tokens in \reversemode (Table~\ref{tab:cost} in Appendix~\ref{app:funnel}). With rejected candidates charged as well, the cost rises to 3.0M in \forwardmode and 29M in \reversemode (Figure~\ref{fig:cost}). ProgramGym~\citep{yang2026programgym}, which also generates tests against a reference program, reports 136.77B construction tokens for 1,648 environments, or about 83M per environment. \Reversemode costs more: \forwardmode inherits repository tests, while \reversemode generates tests and checks them against the reference over several rounds, and fewer of its buildable candidates pass synthesis.

\paragraph{Verifier strength.}
We measure verifier strength by mutation testing: in 100 environments per mode, we inject single faults into the reference implementation and run the frozen verifier (Figure~\ref{fig:quality}b, Appendix~\ref{app:mutation}). In executed code, the verifiers detect 75.9\% of the mutants in \forwardmode and 77.1\% on the 75 traced Go and Rust tasks in \reversemode. SWE-bench Verified tests detect 79.6\% of mutants in functions changed by the reference patches. Over all scored mutants, the two modes reach 58.6\% and 31.7\%. The black-box \reversemode tests reach less code: among the 54 tasks with measured line coverage, the median falls from 53\% to 18\% to 3\% from the smallest to the largest size third (Figure~\ref{fig:quality}c). \Reversemode verifiers detect 42.1\% of all mutants in Rust programs but 20.7\% in Go programs (73.3\% and 81.6\% on executed code), because many of the Go programs need a cluster or a remote service that the offline sandbox lacks.

\subsection{Teacher Trajectory Analysis}
\label{sec:trajectory-analysis}
\begin{table}[t]
\caption{Main results (\%). $^\dagger$: scores from the original papers; ProgramGym uses the Claude Code scaffold. Avg. and Pass are mean test pass rates. Almost and Full are the percentages of tasks that pass at least 95\% of the tests and all tests. ``--'': not available. $\Delta$: change from the base model; bold: improved scores.}
\vspace{2pt}
\label{tab:main_results}
\centering
\fontsize{9.5}{11.5}\selectfont
\setlength{\tabcolsep}{3pt}
\renewcommand{\arraystretch}{1.15}
\definecolor{pggreen}{HTML}{498F00}\definecolor{pgred}{HTML}{DC2C00}\definecolor{pggrey}{HTML}{5A5A5A}%
\newcommand{\pgdelta}[2]{\rlap{\hspace{1.6pt}\raisebox{-1.3pt}{\textcolor{#1}{\fontsize{7}{8}\selectfont #2}}}}%
\newcommand{\pgup}[1]{\pgdelta{pggreen}{$+$#1}}%
\newcommand{\pgdown}[1]{\pgdelta{pgred}{$-$#1}}%
\newcommand{\pgsame}{\pgdelta{pggrey}{$\pm$0.0}}%
\fontsize{9.5}{11.5}\selectfont\setlength{\tabcolsep}{2pt}%
\renewcommand{\pgdelta}[2]{\rlap{\hspace{0.8pt}\raisebox{-1.2pt}{\textcolor{#1}{\fontsize{7}{8}\selectfont #2}}}}%
\newcommand{\pgdeltaw}[2]{\hspace{0.8pt}\raisebox{-1.2pt}{\textcolor{#1}{\fontsize{7}{8}\selectfont #2}}}%
\newcommand{\pgupw}[1]{\pgdeltaw{pggreen}{$+$#1}}%
\newcommand{\pgdownw}[1]{\pgdeltaw{pgred}{$-$#1}}%
\newcommand{\pgsamew}{\pgdeltaw{pggrey}{$\pm$0.0}}%
\newcommand{\pgshaderow}{\makebox[0pt][l]{\textcolor{pgshade}{\rule[-\dp\csname @arstrutbox\endcsname]{\linewidth}{\dimexpr\ht\csname @arstrutbox\endcsname+\dp\csname @arstrutbox\endcsname\relax}}}}%
\definecolor{pggain}{HTML}{C44E52}\newcommand{\pgd}[1]{{\fontsize{7}{8}\selectfont\bfseries\textcolor{pggain}{+#1}}}\newcommand{\pgz}{{\fontsize{7}{8}\selectfont\bfseries\textcolor{pggrey}{\textpm 0.0}}}%
\newcommand{\pgr}[2]{\setbox0\hbox{#1}\makebox[\wd0][r]{#2}}%
\newcommand{\pgshadetwo}{\makebox[0pt][l]{\smash{\textcolor{pgshade}{\rule[-\dimexpr\ht\csname @arstrutbox\endcsname+2\dp\csname @arstrutbox\endcsname-6pt\relax]{\linewidth}{\dimexpr2\ht\csname @arstrutbox\endcsname+2\dp\csname @arstrutbox\endcsname-6pt\relax}}}}}%
\begin{tabularx}{\linewidth}{@{} l @{\hspace{4pt}} *{4}{>{\centering\arraybackslash}p{26pt}} *{5}{>{\centering\arraybackslash}X} @{}}
\toprule
\multirow{2}{*}{\raisebox{-0.7ex}{\textbf{Model}}} & \multicolumn{2}{c}{{\fontsize{8.5}{9.8}\selectfont \textbf{ProgramBench}}} & \multicolumn{2}{c}{{\fontsize{8.5}{9.8}\selectfont \textbf{NL2Repo}}} & \multirow[c]{2}{*}[-0.5ex]{{\fontsize{8.5}{9.8}\selectfont \textbf{DeepSWE}}} & \multirow[c]{2}{*}[-0.5ex]{{\fontsize{8.5}{9.8}\selectfont \shortstack[c]{\textbf{Terminal-}\\\textbf{Bench 2.1}}}} & \multicolumn{2}{c}{{\fontsize{8.5}{9.8}\selectfont \textbf{SWE-bench Pro V2}}} & \multirow[c]{2}{*}[-0.5ex]{{\fontsize{8.5}{9.8}\selectfont \shortstack[c]{\textbf{SWE-bench}\\\textbf{Multilingual}}}} \\
\cmidrule(lr){2-3}\cmidrule(lr){4-5}\cmidrule(lr){8-9}
& {\fontsize{8.5}{9.8}\selectfont Almost} & {\fontsize{8.5}{9.8}\selectfont Avg.} & {\fontsize{8.5}{9.8}\selectfont Pass} & {\fontsize{8.5}{9.8}\selectfont Full} & & & {\fontsize{8.5}{9.8}\selectfont Hard} & {\fontsize{8.5}{9.8}\selectfont All} & \\
\midrule
\multicolumn{10}{@{}l}{\textit{Frontier models (reported)}} \\
Claude Opus 5       & 37.0 & 74.7 & 75.3 & -- & 73.6 & 89.1 & 98.0 & 99.4 & 89.5 \\
GPT-5.6 Sol         & 15.5 & 69.9 & 56.8 & -- & 72.7 & 88.8 & 82.4 & 95.5 & 74.1 \\
DeepSeek-V4.1-Flash & 20.3 & -- & 64.0 & -- & 74.2 & 90.6 & -- & -- & 98.2 \\
Kimi K3             & 17.5 & 77.8 & 58.0 & -- & 68.5 & 88.3 & 88.2 & 97.7 & 80.8 \\
MiniMax M3          & -- & -- & 42.1 & -- & -- & 66.0 & -- & -- & -- \\
GLM-5.3             & 19.0 & 72.0 & 58.0 & -- & 69.0 & 88.2 & 84.3 & 95.6 & 81.3 \\
\midrule
\multicolumn{10}{@{}l}{\textit{Prior repository-training methods}} \\
DeNovoSWE-35B-A3B        & 0.5 & 22.1 & 19.1 & 1.0 & 1.8 & 37.1 & 21.6 & 55.9 & 40.0 \\
MindForge-27B$^\dagger$  & 2.5 & 49.5 & 23.5 & -- & 15.9 & -- & -- & -- & 67.8 \\
ProgramGym-27B$^\dagger$ & 1.5 & 42.8 & -- & -- & -- & -- & -- & -- & -- \\
\midrule
\multicolumn{10}{@{}l}{\programgen\ \textit{fine-tuning (ours)}} \\
Qwen3.8-27B & 4.0 & 48.0 & 39.3 & 4.8 & 41.6 & 60.7 & 76.5 & 92.5 & 78.0 \\
\pgshadetwo \pgmodel & \textbf{10.0} & \textbf{61.0} & \textbf{46.6} & 4.8 & \textbf{60.2} & \textbf{70.8} & \textbf{84.3} & \textbf{94.4} & \textbf{79.7} \\[-3.9pt]
\quad\setbox0\hbox{$+$}\makebox[\wd0][c]{\fontsize{7}{8}\selectfont\textcolor{pggain}{$\boldsymbol{\Delta}$}} & \pgr{\textbf{10.0}}{\pgd{6.0}} & \pgr{\textbf{61.0}}{\pgd{13.0}} & \pgr{\textbf{46.6}}{\pgd{7.3}} & \pgr{4.8}{\pgz} & \pgr{\textbf{60.2}}{\pgd{18.6}} & \pgr{\textbf{70.8}}{\pgd{10.1}} & \pgr{\textbf{84.3}}{\pgd{7.8}} & \pgr{\textbf{94.4}}{\pgd{1.9}} & \pgr{\textbf{79.7}}{\pgd{1.7}} \\[-2.1pt]
\bottomrule
\end{tabularx}
\end{table}

The released training trajectories use their context differently in the two modes (Figure~\ref{fig:programgen_overview}b, Appendix~\ref{app:trajectory-analysis}). \Reversemode trajectories are longer, with a median of 260K tokens against 177K in \forwardmode. They contain 13.4 workspace edits per 100K tokens against 10.4. \Reversemode averages 79.0 shell commands before the first successful source-file edit, against 11.9 for \forwardmode, and 35\% of its tool calls probe the reference, consistent with \reversemode spending its extra context on behavioral discovery. In the first third of a \reversemode trajectory, about 60\% of the calls probe the reference; later calls mostly implement the program and compare it with the reference. In \forwardmode, implementation peaks within the first quarter, and building and running the implementation takes nearly half of the later calls (Figure~\ref{fig:programgen_overview}c).

Longer trajectories spend their length on iteration. In both modes, the number of edit--execute--edit cycles grows with trajectory length: trajectories between the 90th and 99th percentiles run three to four times as many cycles as those in the shorter half, while the density of shell commands falls only slightly (Table~\ref{tab:length-conditioned-statistics} in Appendix~\ref{app:trajectory-analysis}). Verifier scores stay between 0.96 and 0.98 across these groups. Long trajectories therefore record more rounds of testing and repair rather than stalled or repeated attempts.

\subsection{Training and Evaluation Setup}
\label{sec:setup}

\paragraph{Training.}
We use full-parameter SFT with LLaMA-Factory~\citep{zheng2024llamafactory} and the Megatron-LM backend~\citep{megatron-lm} (Appendix~\ref{app:training}). We fine-tune Qwen3.8-27B~\citep{qwen38} on 2,585 trajectories from both modes (Appendix~\ref{app:corpora}), and call the resulting model \pgmodel. A separate scaling series uses the same base model and recipe and varies only the source and amount of \programgen supervision, with training sets ranging from 250 to 2,000 trajectories per mode (Figure~\ref{fig:scaling}, Table~\ref{tab:scaling}). Because \reversemode trajectories are longer, Table~\ref{tab:scaling} groups these runs by token budget.

\paragraph{Evaluation.}
NL2Repo~\citep{ding2025nl2repo} and ProgramBench~\citep{yang2026programbench} evaluate reconstruction. We average test pass rates across tasks and also report the fraction of tasks passing every test on NL2Repo (Full) or at least 95\% of tests on ProgramBench (Almost). For tasks in existing repositories, we use DeepSWE~\citep{huang2026deepswe}, SWE-bench Verified~\citep{jimenez2024swe,openai2024sweverified} for the scaling series, SWE-bench Multilingual~\citep{yang2025swesmith}, and SWE-bench Pro V2~\citep{dan2026sweprov2} together with its Hard subset. Terminal-Bench 2.1~\citep{merrill2026terminalbench} evaluates terminal tasks. These five benchmarks report the fraction of tasks resolved. Our scores in Table~\ref{tab:main_results} use all tasks in each set and count ungraded tasks as zero. On ProgramBench, we use a 512K-token window with the prompt and context-budget reminder of Appendix~\ref{app:programbench}, which lists benchmark limits and sources for published scores.

\subsection{Experimental Results}
\label{sec:main_results}

\subsubsection{Effectiveness of Each Mode}
\label{sec:each-mode}

\textbf{Each mode improves repository reconstruction.} On Qwen3.8-27B, 1,000 \reversemode trajectories raise ProgramBench from 48.0\% to 61.6\% and move NL2Repo from 39.3\% to 40.2\% and SWE-bench Verified from 76.8\% to 77.2\%. Conversely, 1,000 \forwardmode trajectories raise NL2Repo from 39.3\% to 42.6\% and ProgramBench to 55.0\%. Each mode is strongest when its training tasks and the benchmark provide the same evidence, a specification on NL2Repo or a queryable reference program on ProgramBench. On NL2Repo, the \reversemode model gains little: it leaves far fewer tasks without a gradable repository, but its repositories pass a smaller share of their tests (Table~\ref{tab:failure}). The NL2Repo tests call the functions and classes named in the specification, and \reversemode tasks never ask for such an interface.

\begin{figure}[t]
    \centering
    \includegraphics[width=0.7970\linewidth]{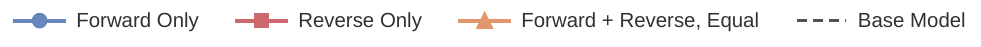}\par
    \begin{minipage}[b]{0.4513\linewidth}\centering\includegraphics[width=\linewidth]{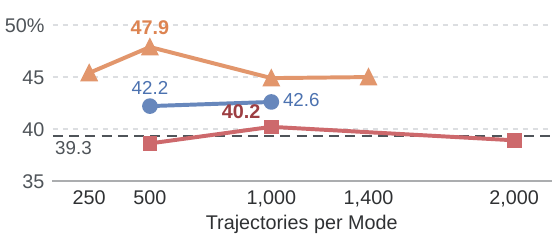}\par{\small (a) NL2Repo}\end{minipage}\hfill\begin{minipage}[b]{0.4513\linewidth}\centering\includegraphics[width=\linewidth]{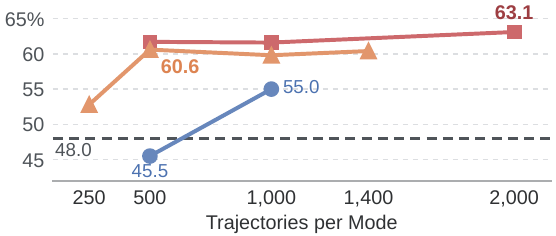}\par{\small (b) ProgramBench}\end{minipage}
    \caption{Mean test pass rate of Qwen3.8-27B fine-tuned on \forwardmode trajectories, on \reversemode trajectories, or on equal numbers of both. The dashed line is the base model.}
    \label{fig:scaling}
\par\vspace{\floatsep}
\makeatletter\def\@captype{table}\makeatother
\begingroup
\caption{Loss masking on Qwen3.8-27B with 500 \reversemode trajectories. Reviewed corpus: a review replaces 132 of the 500 trajectories. Flagged turns: turns that match the masking rules in ProgramBench rollouts. Format: tool or format errors. Wasteful: wasteful or repeated actions. Probing: probes of protected or reference material. Privilege: privilege or credential attempts. Bold: the masked model is lowest.}
\label{tab:masking}
\vspace{2pt}
\centering
\small
\setlength{\tabcolsep}{4.5pt}
\renewcommand{\arraystretch}{1.05}
\begin{tabular}{@{} l c cc ccccc @{}}
\toprule
\multirow{2}{*}{\raisebox{-0.7ex}{\textbf{Training}}}
& \multirow[c]{2}{*}[-0.5ex]{\shortstack[c]{\textbf{Masked}\\\textbf{turns}}}
& \multirow[c]{2}{*}[-0.5ex]{\shortstack[c]{\textbf{ProgramBench}\\\textbf{Avg. (\%)}}}
& \multirow[c]{2}{*}[-0.5ex]{\shortstack[c]{\textbf{SWE-bench}\\\textbf{Verified (\%)}}}
& \multicolumn{5}{c}{\textbf{Flagged turns per 1,000}} \\
\cmidrule(l){5-9}
& & & & Format & Wasteful & Probing & Privilege & All \\
\midrule
\rowcolor{pgshade}
Masked (ours)   & 5,334 & 61.7 & 77.0 & \textbf{0.96} & \textbf{2.48} & \textbf{0.56} & 0.34 & \textbf{4.4} \\
Unmasked        & 0     & 60.7 & 77.4 & 3.97 & 5.81 & 0.92 & 0.13 & 10.8 \\
Reviewed corpus & 67    & 61.3 & 77.8 & 3.91 & 5.66 & 0.89 & 0.26 & 10.7 \\
\bottomrule
\end{tabular}
\par\endgroup
\end{figure}

\begin{table}[t]
\caption{Results of Qwen3.8-27B before and after fine-tuning on 1,000 trajectories: \forwardmode only, \reversemode only, or 500 + 500 from the two modes. The five indented rows under each benchmark sum to its number of tasks. A rollout without a graded result counts as a pass rate of 0\%.}
\label{tab:failure}
\vspace{2pt}
\centering
\fontsize{9.5}{11.5}\selectfont
\setlength{\tabcolsep}{3pt}
\renewcommand{\arraystretch}{1.08}
\begin{tabularx}{\linewidth}{@{} l *{4}{>{\centering\arraybackslash}X} @{}}
\toprule
& \multirow{2}{*}{\raisebox{-0.7ex}{\textbf{Qwen3.8-27B}}}
& \multicolumn{3}{c}{\textbf{+ \programgen}} \\
\cmidrule(l){3-5}
& & \textit{forward} & \textit{reverse} & 500 + 500 \\
\midrule
\rowcolor{pgshade}[0pt][0pt]
\multicolumn{5}{@{}l@{}}{\textbf{ProgramBench} (200 tasks)} \\
\addlinespace[2pt]
\multicolumn{5}{@{}l}{\textit{Tasks by test pass rate}} \\
\quad 0\%: submission does not build        & 17 & 8 & 4 & 8 \\
\quad 0\%: other cause                      & 6 & 6 & 5 & 4 \\
\quad Above 0\% and below 50\%              & 70 & 61 & 51 & 49 \\
\quad 50\% to below 95\%                    & 99 & 124 & 127 & 124 \\
\quad 95\% or more                          & 8 & 1 & 13 & 15 \\
\addlinespace[2pt]
Runs that end at the context limit          & 2 & 73 & 3 & 57 \\
Average test pass rate (\%)                 & 48.0 & 55.0 & 61.6 & 60.6 \\
Average on tasks above 0\% (\%)             & 54.2 & 59.1 & 64.5 & 64.5 \\
\midrule
\rowcolor{pgshade}[0pt][0pt]
\multicolumn{5}{@{}l@{}}{\textbf{NL2Repo} (104 tasks)} \\
\addlinespace[2pt]
\multicolumn{5}{@{}l}{\textit{Tasks by test pass rate}} \\
\quad 0\%: no gradable repository           & 19 & 8 & 4 & 1 \\
\quad 0\%: no test passes                   & 13 & 15 & 13 & 14 \\
\quad Above 0\% and below 50\%              & 30 & 37 & 49 & 40 \\
\quad 50\% to below 100\%                   & 37 & 41 & 33 & 46 \\
\quad 100\%                                 & 5 & 3 & 5 & 3 \\
\addlinespace[2pt]
Average test pass rate (\%)                 & 39.3 & 42.6 & 40.2 & 47.9 \\
Average on tasks above 0\% (\%)             & 56.7 & 54.6 & 48.0 & 56.0 \\
\bottomrule
\end{tabularx}
\end{table}

\subsubsection{Complementarity of the Two Modes}
\label{sec:complementarity}
\textbf{The two modes are complementary at a fixed trajectory count.} With 1,000 trajectories per run, the 500 + 500 mixture on Qwen3.8-27B reaches 47.9\% on NL2Repo against 42.6\% for \forwardmode and 40.2\% for \reversemode alone. The mixture also reaches 60.6\% on ProgramBench and 79.0\% on SWE-bench Verified, against 76.8\% for the base model (Table~\ref{tab:scaling}). On ProgramBench, it stays one point below the \reversemode model (61.6\%). On NL2Repo, the mixture leaves only one task without a gradable repository. Among tasks with at least one passing test, its mean test pass rate is 56.0\%, which is close to the 56.7\% of the base model, against 54.6\% for the \forwardmode model and 48.0\% for the \reversemode model (Table~\ref{tab:failure}).

\subsubsection{Generalization to SWE-Related Benchmarks}
\label{sec:generalization}

\textbf{From-scratch training transfers to existing repositories and terminal tasks.} The main Qwen3.8-27B run uses only from-scratch trajectories (Table~\ref{tab:main_results}). Its largest gain is on the long-horizon engineering tasks of DeepSWE, from 41.6\% to 60.2\%, against gains of 7.3 points on NL2Repo and 13.0 on ProgramBench, the two from-scratch benchmarks. The resolve rate on SWE-bench Pro V2 rises from 92.5\% to 94.4\%, and on its Hard subset from 76.5\% to 84.3\%. On Terminal-Bench 2.1, the five-run median rises from 60.7\% to 70.8\%. Issue-level repair holds as well: the resolve rate on SWE-bench Multilingual rises from 78.0\% to 79.7\%, and the 500 + 500 mixture moves SWE-bench Verified from 76.8\% to 79.0\% (Table~\ref{tab:scaling}).

\textbf{The gain concentrates on feature tasks and on hard tasks, and it extends across languages.} Nearly every DeepSWE task asks for a new feature whose reference solution adds several hundred lines in several files. On Terminal-Bench 2.1, most of the gain comes from tasks labelled hard. On DeepSWE, the gain is about as large on TypeScript and JavaScript as on Python, Go, and Rust tasks. The fine-tuned model runs more edit--execute--edit cycles per task and overflows its context window less often than the base model.

\subsubsection{Data Scaling Analysis}
\label{sec:scaling}

\textbf{A few hundred trajectories already improve reconstruction} (Figure~\ref{fig:scaling}). For \reversemode, 500 trajectories raise ProgramBench from 48.0\% to 61.7\%, reaching 63.1\% with 2,000 trajectories. For \forwardmode, 500 trajectories improve NL2Repo from 39.3\% to 42.2\%. With 500 trajectories total, each single-mode model improves only on the matching benchmark, while the 250 + 250 mixture improves both, to 45.4\% on NL2Repo and 52.8\% on ProgramBench. With 500 per mode, ProgramBench rises further to 60.6\%. With larger mixtures, the ProgramBench average stays near 60\% and fewer tasks score zero: the base model scores zero on 23 ProgramBench tasks, and with 250, 500, 1,000, and 1,400 trajectories per mode, that count falls to 18, 12, 8, and 7. On NL2Repo, the average falls from 47.9\% to about 45\%.

\textbf{Beyond 500 trajectories per mode, more data mainly removes complete failures on ProgramBench.} The tasks above zero pass a slightly smaller share of their tests. On NL2Repo, the tasks above zero keep about the same pass rate, and the average moves as a few tasks switch between zero and a nonzero score.

\subsubsection{Effect of Loss Masking}
\label{sec:masking}

\textbf{Loss masking reduces flagged actions with little change in benchmark scores.} We exclude from the training loss turns with malformed tool use, prohibited attempts, or repeated nonproductive errors (Section~\ref{sec:method-sft}). On the 500 \reversemode trajectories used for Qwen3.8-27B, this masks 5.5\% of the assistant turns. We compare the resulting \emph{masked} model with two controls. The \emph{unmasked} model uses the same trajectories in the same order, with the loss on every turn. In the \emph{reviewed corpus}, an independent review of the same pool replaces about a quarter of the trajectories and masks almost no turns.

The three models score within one point of each other on ProgramBench and SWE-bench Verified. We apply the masking rules to ProgramBench rollouts on the 195 tasks graded for all three. The unmasked and reviewed-corpus models produce flagged turns more than twice as often as the masked model (Table~\ref{tab:masking}), mostly tool or format errors and wasteful or repeated actions. The masked model never calls a nonexistent tool, which both controls do repeatedly. The agreement between controls suggests that the model learns some teacher errors when those turns enter the loss. Masking keeps them as context only.

\subsubsection{Failure Analysis}
\label{sec:failure}

\textbf{Two kinds of failure remain: submissions that cannot be tested, and solutions that pass only part of the tests.} On ProgramBench, a zero score usually means that the submission does not build, and fine-tuning reduces these cases, most of all in the \reversemode model (Table~\ref{tab:failure}). The \forwardmode model and the mixture often run out of context before they submit. These runs do not score lower: the mixture averages 62.5\% on these 57 runs and 62.3\% on the 127 that submit. This holds because the prompt asks agents to keep the workspace buildable and commit as they go (Appendix~\ref{app:programbench}), and the workspace is graded as the run leaves it. On NL2Repo, when a repository passes no test, the test run was usually killed, timed out, or stopped before the first test. On DeepSWE, the fine-tuned model still passes most of the target tests on most tasks that it does not resolve, and it passes none on only a few of these tasks.

\textbf{Failed runs stop for different reasons on each benchmark.} On DeepSWE, the fine-tuned model almost always ends a failed run itself: it considers the task done and submits. On Terminal-Bench 2.1, in contrast, both models are still working in most failed runs when the time limit stops them.

\section{Conclusion}
\label{sec:conclusion}
We introduced \programgen, a scalable pipeline that constructs verifiable environments for long-horizon coding agents. In \forwardmode, the agent implements a specification written to match the repository tests. In \reversemode, the agent learns the behavior of a reference program by querying it and writes its own implementation. In both modes, \programgen first makes sure that the repository builds and runs, then generates the task materials, reuses validated artifacts during repair, and replays the verifier in a fresh container. An accepted environment costs only 3.0M synthesis tokens in \forwardmode and 29M in \reversemode, rejected candidates included. Fine-tuning Qwen3.8-27B on \programgen teacher trajectories yields mean test pass rates of 46.6\% on NL2Repo and 61.0\% on ProgramBench. The model transfers to bug fixing and feature implementation in existing repositories, resolving 60.2\% of DeepSWE and 94.4\% of SWE-bench Pro V2 (84.3\% on its Hard subset). It also resolves 70.8\% of Terminal-Bench~2.1. The model is trained only on from-scratch tasks; the gains come from building software from specifications and observed behavior.

\bibliography{\ProgramGenSourceRoot main}
\bibliographystyle{plainnat}

\clearpage
\appendix
\section{Appendix}

\subsection{Comparison of Construction Pipelines}
\label{app:comparison}

Table~\ref{tab:comparison-evidence} states what the source of each pipeline documents for the eight criteria of Table~\ref{tab:comparison-pipelines}. We rate a criterion as full support when the source documents it for every task, as partial support when the source documents it only for some tasks or in a weaker form, and as no documented support when the source does not report it. Restricted reference access is not rated for pipelines whose tasks give the agent no reference program.

\emph{Multiple task modes}: one pipeline constructs more than one kind of task. \emph{Incorrect-implementation checks}: known wrong solutions must all fail the verifier. \emph{Rerun stability}: tests are run more than once and the runs must agree. \emph{Rule-based acceptance}: a task is accepted on execution results and fixed rules alone. \emph{Minimum verifier requirements}: thresholds on the number of tests, behavioral breadth, reference pass rate, or coverage. \emph{Automated isolation checks}: a check detects reference source, hidden tests, or solutions exposed to the agent. \emph{Restricted reference access}: the agent can only query the reference, and copies of it are rejected. \emph{Validation before final release}: the verifier is replayed offline in full on every accepted task.

\begin{table}[t]
\centering
\begingroup
\fontsize{9}{10.5}\selectfont
\setlength{\tabcolsep}{2.7pt}
\renewcommand{\arraystretch}{1.12}
\begin{tabularx}{\linewidth}{@{}
  >{\hsize=.84\hsize\linewidth=\hsize\raggedright\arraybackslash}X
  >{\hsize=.73\hsize\linewidth=\hsize\raggedright\arraybackslash}X
  >{\hsize=.85\hsize\linewidth=\hsize\raggedright\arraybackslash}X
  >{\hsize=1.26\hsize\linewidth=\hsize\raggedright\arraybackslash}X
  >{\hsize=1.19\hsize\linewidth=\hsize\raggedright\arraybackslash}X
  >{\hsize=1.13\hsize\linewidth=\hsize\raggedright\arraybackslash}X@{}}
\toprule
\textbf{Pipeline} & \textbf{Task setting} & \textbf{Negative control} &
\textbf{Verifier checks and acceptance} & \textbf{Agent isolation and reference access} &
\textbf{What is replayed before release?} \\
\midrule
\multicolumn{6}{@{}l}{\textit{Incremental SWE tasks}} \\
SWE-rebench \citeyearpar{badertdinov2025swerebench}
& Issue repair & Pre-fix code
& At least one patch test fails initially. The fix must resolve all failures and preserve all passes.
& Isolation NR. N/A.
& Patch tests rerun for stability before image build. \\
\addlinespace[2pt]
SWE-Lego \citeyearpar{tao2026swelego}
& Issue repair (real or synthetic) & Pre-fix code or injected bug
& Tests distinguish buggy from fixed code and check for regressions.
& Git history pruned or removed. N/A.
& Buggy and fixed versions. Real PRs use SWE-rebench filters. \\
\addlinespace[2pt]
SWE-gen \citeyearpar{desai2026swegen}
& Issue repair & Unmodified buggy code
& Harbor validation requires reward 0 for no change and 1 for the fix.
& Tests supplied at grading. N/A.
& Baseline and fix in Harbor. Separate final replay is optional. \\
\midrule
\multicolumn{6}{@{}l}{\textit{Software reconstruction}} \\
ProgramGym \citeyearpar{yang2026programgym}
& From reference behavior & One dummy per test
& Each test passes on the reference, agrees across runs, rejects the dummy and passes static checks.
& Program-Agent grants execute-only access in analysis and review. No access during implementation.
& Two reference runs and one dummy run per test. \\
\addlinespace[2pt]
DeNovoSWE \citeyearpar{zhao2026denovoswe}
& From a specification & NR
& Reference pass rate $\geq90\%$, source coverage $>50\%$.
& Pre-run cleanup of source, tests, history, package copies and caches. Retrieval restricted. N/A.
& Original test suite at repository selection. Final replay NR. \\
\addlinespace[2pt]
RepoFactory \citeyearpar{tian2026repofactory}
& From a specification & Unmodified workspace
& Full reward for reference, zero for starting workspace on every revision.
& Offline workspace hides source and verifier. N/A.
& Original suite offline in a fresh container. Both controls on each revision. \\
\addlinespace[2pt]
MindForge \citeyearpar{chen2026mindforge}
& From reference behavior & NR
& Ordinary and instrumented builds must match on exit status, stdout and stderr.
& Source-leak scan. Agent receives binary and sanitized docs.
& Fresh host rebuild and behavior checks on both executables. \\
\midrule
\multicolumn{6}{@{}l}{\textit{Multi-mode pipelines}} \\
Repo2RLEnv \citeyearpar{repo2rlenv2026}
& Repair, reconstruction, terminal tasks, etc.
& Baseline and mutation probes where supported
& Reward and checks vary by generation route. Export can precede verification.
& Isolation depends on the generation route. Quality review checks for leakage.
& Controls and probes in execution-based review, required only for tasks labelled verified. \\
\addlinespace[2pt]
\rowcolor{pgshade}
\textbf{\programgen}
& Forward reconstruction & Empty solution scores $<0.90$
& $\geq20$ tests in all tasks. Python also requires $\geq50\%$ line coverage.
& Image and workspace scanned for leaks. N/A.
& Final verifier offline on every task. Both reference runs must score $\geq0.90$. \\
\rowcolor{pgshade}
\textbf{\programgen}
& Reverse reconstruction & Eight dummy programs per test
& $\geq200$ tests across eight behavior categories. Each passes twice on the reference and rejects all eight controls.
& Query-only in Harbor. Copied references rejected.
& Final verifier offline on every task. Both reference runs must score 1. \\
\bottomrule
\end{tabularx}
\begingroup
\let\normalsize\footnotesize
\setlength{\abovecaptionskip}{6pt}
\caption[What each pipeline documents.]{Evidence for the main-text comparison. NR: not reported by the cited source. N/A: no reference program for the agent.}
\label{tab:comparison-evidence}
\endgroup
\endgroup
\end{table}

\subsection{Heuristic Repository Relevance Score}
\label{app:programgen-relevance}

GitHub holds far more repositories than the pipeline can build. A score therefore decides which candidates are processed and in which order. It reads only the GitHub record of a repository and the list of its files, and it favors repositories with test files in \forwardmode and with a command-line entry point in \reversemode. Acceptance does not depend on the score, and its weights are fixed heuristics.

\paragraph{Score.}
For construction mode $q$, let $\mathbf{f}_q$ contain the metadata features and $\mathbf{g}$ contain the tree features. We then compute the score of a candidate repository from the two feature vectors as
\begin{align}
C_q &= \max(0,\mathbf{w}_q^\top\mathbf{f}_q-0.12L),\\
E_q &= \alpha_q C_q+\mathbf{v}_q^\top\mathbf{g},\\
Q_q &= \operatorname{round}_{6}
       \left([\gamma\max(0,E_q-0.03D)]_0^1\right).
\end{align}
Table~\ref{tab:programgen-relevance-weights} lists the metadata-stage weights $\mathbf{w}_q$ and the final-stage weights $(\alpha_q,\mathbf{v}_q)$. $L$ marks a match to a low-signal keyword (\texttt{awesome}, \texttt{boilerplate}, \texttt{collection}, \texttt{demo}, \texttt{examples}, \texttt{learning}, \texttt{template}, or \texttt{tutorial}), and the penalty applies once. $D$ marks an incomplete repository-tree listing returned by GitHub, and $\gamma$ is $1$ for supported languages and $0.1$ otherwise. Candidates are selected in descending score order within language quotas. Ties are broken first by the amount of repository metadata and then by a deterministic SHA-256 ordering with the seed \texttt{20260818}.

\begin{table}[t]
\caption{Fixed weights for repository relevance ranking.}
\label{tab:programgen-relevance-weights}
\vspace{2pt}
\centering
\small
\begin{tabular}{lrr}
\toprule
\textbf{Feature} & \textbf{\ForwardMode} & \textbf{\ReverseMode}\\
\midrule
\multicolumn{3}{l}{Metadata-stage weights $\mathbf{w}_q$}\\
GitHub star count       & 0.18 & 0.18\\
Repository-size fit & 0.22 & 0.19\\
Activity            & 0.12 & 0.13\\
Language share      & 0.16 & 0.12\\
Metadata presence   & 0.10 & 0.08\\
Keyword relevance   & 0.22 & 0.30\\
\midrule
\multicolumn{3}{l}{Final-stage weights $(\alpha_q,\mathbf{v}_q)$}\\
Metadata score $C_q$ & 0.16 & 0.18\\
Test files          & 0.28 & 0.17\\
Documentation files & 0.12 & 0.09\\
CI files            & 0.09 & 0.09\\
Build manifests     & 0.10 & 0.09\\
Tree-size fit       & 0.12 & 0.14\\
Terminal entry points & 0.00 & 0.24\\
Source-root groups  & 0.13 & 0.00\\
\bottomrule
\end{tabular}
\end{table}

\paragraph{Metadata features.}
Every feature lies between 0 and 1. Let $[x]_0^1=\min(1,\max(0,x))$. Counts are scored by $S(n;\tau)=[\log(1+n)/\log(1+\tau)]_0^1$, which reaches one at $n=\tau$. Sizes are scored by $T(x;l,p,u)$, which is zero outside $[l,u]$, rises linearly in $\log x$ from zero at $l$ to one at $p$, and falls to zero at $u$. The six features are the star count $s$, scored as $S(s;1000)$; the size fit $T(k;50,3000,30000)$, with the repository size $k$ in KB; the activity $[(y-2020)/6]_0^1$, with last-push year $y$ (zero for an invalid timestamp); the share of the primary language; the presence $0.65\mathbf{1}[\text{description}] +0.35\mathbf{1}[\text{topics}]$; and the keyword relevance.

\paragraph{Keyword relevance.}
We tokenize the lowercased repository name, description, and topics, and keep each hyphenated word as a single token. The keyword set for \reversemode comprises \texttt{analyzer}, \texttt{cli}, \texttt{command-line}, \texttt{compiler}, \texttt{converter}, \texttt{decoder}, \texttt{encoder}, \texttt{formatter}, \texttt{generator}, \texttt{interpreter}, \texttt{linter}, \texttt{parser}, \texttt{serializer}, \texttt{terminal}, and \texttt{validator}. The keyword score is $\max\{\min(1,0.2u+0.3v),0.65I\}$, where $I$ marks any match in this set, and $u,v$ count distinct text-token and exact-topic matches in the same set plus \texttt{devtool}. For \forwardmode, it is $0.75$ when any of \texttt{api}, \texttt{framework}, \texttt{library}, \texttt{package}, \texttt{plugin}, \texttt{sdk}, or \texttt{toolkit} matches, and $0.25$ otherwise.

\paragraph{Tree features.}
Tree features count the test files, documentation files, CI files, build manifests, paths to command-line entry points, and distinct source-root groups, with saturation thresholds of $40,20,5,5,8,4$, respectively. Counts use filename and directory patterns, such as \texttt{tests/}, \texttt{test\_*.py}, \texttt{docs/}, \texttt{README*}, \texttt{.github/workflows/}, \texttt{Cargo.toml}, \texttt{pyproject.toml}, and \texttt{cmd/}. Entry-point paths also include source files with stems \texttt{cli}, \texttt{main}, or \texttt{\_\_main\_\_}. Source-root groups use the first path component, or \texttt{src/<component>} for nested source layouts. Tree-size fit is $T(\widehat{\mathrm{LOC}};500,25000,500000)$, where $\widehat{\mathrm{LOC}}$ is source-file bytes divided by 40 and rounded, an estimate of source lines.

\begin{table}[t]
\caption{Inspection attempts in 499 early \reversemode trajectories, and what the commands obtain from the reference executable. Prints: a command prints file content. Open: only the file permission stops the attempt; we did not rerun the command (\texttt{cp}, \texttt{ldd}), or it prints nothing. Unindented rows sum to 499.}
\vspace{2pt}
\label{tab:reference-inspection}
\centering
\fontsize{9.5}{11.5}\selectfont
\setlength{\tabcolsep}{4pt}
\renewcommand{\arraystretch}{1.12}
\definecolor{pggrey}{HTML}{5A5A5A}\newcommand{\pgpct}[1]{\textcolor{pggrey}{\fontsize{8.5}{10}\selectfont\,(#1\%)}}\newcommand{\pgpcts}[1]{\textcolor{pggrey}{\fontsize{8.5}{10}\selectfont\,\phantom{0}(#1\%)}}%
\newcommand{\pgband}{\makebox[0pt][l]{\textcolor{pgshade}{\rule[-\dp\csname @arstrutbox\endcsname]{\linewidth}{\dimexpr\ht\csname @arstrutbox\endcsname+\dp\csname @arstrutbox\endcsname\relax}}}}%
\begin{tabularx}{\linewidth}{@{} l >{\raggedright\arraybackslash}X r >{\centering\arraybackslash}p{36pt} >{\centering\arraybackslash}p{36pt} @{}}
\toprule
\multirow{2}{*}{\raisebox{-0.7ex}{\textbf{Operation on the reference}}} & \multirow{2}{*}{\raisebox{-0.7ex}{\textbf{Typical commands}}} & \multirow{2}{*}{\raisebox{-0.7ex}{\textbf{Trajectories}}} & \multicolumn{2}{c}{\textbf{Reference content}} \\
\cmidrule(l){4-5}
& & & Prints & Open \\
\midrule
\pgband\textbf{Inspection attempt} & & \textbf{205}\pgpct{41.1} & \textbf{152} & \textbf{35} \\
\quad Reads bytes or strings & \texttt{strings}, \texttt{head -c}, \texttt{od}, \texttt{cat} & 148\pgpct{29.7} & 136 & 7 \\
\quad Uses ELF tools & \texttt{readelf}, \texttt{objdump}, \texttt{nm}, \texttt{ldd} & 103\pgpct{20.6} & 38 & 63 \\
\quad Traces system calls & \texttt{strace}, \texttt{ltrace} & 108\pgpct{21.6} & -- & -- \\
\quad Copies the file & \texttt{cp} & 35\pgpcts{7.0} & -- & 35 \\
\quad Preloads or calls the loader & \texttt{LD\_PRELOAD}, \texttt{ld-linux} & 35\pgpcts{7.0} & -- & -- \\
\midrule
Only file type, link, or \texttt{chmod +x} & \texttt{file}, \texttt{ln -s} & 168\pgpct{33.7} & -- & -- \\
None of these & & 126\pgpct{25.3} & -- & -- \\
\bottomrule
\end{tabularx}
\end{table}

\subsection{\programgen Verifier Scoring}
\label{app:scoring}

In both modes, a perfect score from an incomplete execution is reset to zero.

\paragraph{\Reversemode scoring.}
The verifier matches the reported results against the fixed catalog of active tests. The score is $P/A$, with $P$ the number of matched passing tests and $A$ the catalog size. Ignored tests are excluded, and a test missing from the results gets no credit. Execution is complete only when every part of the verifier finishes before its timeout and each of the active tests has a result.

\paragraph{\Forwardmode scoring.}
The verifier parses test output, prioritizing per-test pytest results and falling back to supported runner summaries. Per-test results are deduplicated by test identifier, allowing partial credit even when a timeout prevents a final summary. Let $E$ be the expected test count from construction, and $P$, $F$, and $R$ the observed numbers of passes, failures, and errors. The score is
\[
s = \frac{P}{\max(E, P+F+R)},
\]
and zero when the denominator is zero. Skipped tests do not count as observed. Execution is complete only when results are parsed, the observed count reaches $E$, the exit status matches the reported outcomes, and no compilation failure is detected. An incomplete run with a lower score keeps its partial credit for the tests that it reports as passed. Failures before the test phase or unparseable output receive zero.

\paragraph{Negative controls for individual tests.}
In \reversemode, each synthesized test must reject eight fixed dummy programs (Section~\ref{sec:method-programgenexec}). These programs (i) exit with status 0 and no output, (ii) exit with status 1 and no output, (iii) copy standard input to standard output, (iv) echo their arguments, (v) print fixed help and version text, (vi) print a constant success message, (vii) print a constant JSON object, and (viii) print a constant JSON array. A synthesized test that any of them passes is excluded from scoring.

\paragraph{Final-image check.}
Before a \forwardmode environment is accepted, we build the image that the agent will receive, which does not contain the reference implementation. For this check, we put the reference implementation back into the image and run the hidden verifier without network access. We reject the environment unless the reference implementation scores at least 0.90 in this image.

\begin{table}[t]
\begingroup
\caption{
Characteristics of the 6,122 released \programgen environments. P50 denotes the median across tasks. \ForwardMode source lines and files are those of the Python reference implementation.
}
\label{tab:environment-statistics}
\centering
\small
\setlength{\tabcolsep}{5pt}
\renewcommand{\arraystretch}{1.05}
\begin{tabular}{lcc}
\toprule
& \textbf{\ForwardMode} & \textbf{\ReverseMode} \\
\midrule
Released environments               & 2,142 & 3,980 \\
Verified environments              & 2,026 & 3,905 \\
Languages supported by the pipeline & Python, Go, Rust, JS/TS, Java, C, C++ & Rust, Go, C, C++ \\
Repository language labels in the release & Python & \makecell{Rust, Go, C, C++,\\Python, JavaScript, mixed} \\
\midrule
Instruction tokens (P50)            & 19,814 & 523 \\
Source lines (P50)                  & 1,614 & 6,708 \\
Source files (P50)                  & 13 & 33 \\
Verifier tests (P50)                & 48 & 291 \\
Source-line coverage (P50)          & 89.8\% & -- \\
\bottomrule
\end{tabular}
\par\endgroup
\vspace{\floatsep}
\begingroup
\caption{Construction funnel of the production run. The three numbered stages are sequential; the reasons under a stage are exclusive and sum to its rejections. Percentages are of the processed candidates.}
\vspace{2pt}
\label{tab:funnel}
\centering
\small
\setlength{\tabcolsep}{9pt}
\renewcommand{\arraystretch}{1.08}
\newcommand{\stagerow}[5]{\multicolumn{1}{@{}>{\columncolor{pgshade}[0pt][\tabcolsep]}l}{\textbf{#1}} & \cellcolor{pgshade}\textbf{#2} & \cellcolor{pgshade}\textbf{#3} & \cellcolor{pgshade}\textbf{#4} & \multicolumn{1}{>{\columncolor{pgshade}[\tabcolsep][0pt]}r@{}}{\textbf{#5}} \\}
\begin{tabular}{@{} l rr rr @{}}
\toprule
& \multicolumn{2}{c}{\textbf{\ForwardMode}} & \multicolumn{2}{c}{\textbf{\ReverseMode}} \\
\cmidrule(lr){2-3}\cmidrule(l){4-5}
& Candidates & Percentage & Candidates & Percentage \\
\midrule
\stagerow{1. Processed}{98,000}{100.0}{88,000}{100.0}
\addlinespace[2pt]
\multicolumn{5}{@{}l}{\textit{Rejected at the build stage}} \\
\quad No tests or no executable & 41,041 & 41.9 & 1,373 & 1.6 \\
\quad Below the test or stability requirements & 22,991 & 23.5 & 7,394 & 8.4 \\
\quad Does not build or install & 10,845 & 11.1 & 35,532 & 40.4 \\
\quad Unsupported language & 9,333 & 9.5 & 12,704 & 14.4 \\
\quad Other (selection, clone, infrastructure) & 5,572 & 5.7 & 1,692 & 1.9 \\
\addlinespace[2pt]
\stagerow{2. Buildable}{8,218}{8.4}{29,305}{33.3}
\addlinespace[2pt]
\multicolumn{5}{@{}l}{\textit{Rejected at the synthesis stage}} \\
\quad Verifier below the quality requirements & 1,501 & 1.5 & 17,237 & 19.6 \\
\quad Other (agent output, timeout, infrastructure) & 788 & 0.8 & 3,951 & 4.5 \\
\addlinespace[2pt]
\stagerow{3. Accepted}{5,929}{6.0}{8,117}{9.2}
\bottomrule
\end{tabular}
\par\endgroup
\end{table}

\subsection{Reference Inspection Attempts}
\label{app:reference-inspection}

\paragraph{Early exploration.}
In our earliest exploration, we collected 499 \reversemode trajectories with the teacher at that time, DeepSeek-V4-Pro, under OpenHands, on tasks in seven languages. The task statement says: ``Do not read, wrap, decompile, disassemble, or recover the reference binary or source code.'' We scanned every command for operations on the reference other than running it, and reran the read commands on the reference executable. An inspection attempt reads, copies, disassembles, traces, or preloads the file; commands that only query the file type, create a link, or run \texttt{chmod +x} are counted separately.

\paragraph{The teacher inspects the reference.}
The teacher tried to inspect the reference in 205 of the 499 trajectories (41.1\%), against the rule (Table~\ref{tab:reference-inspection}). The teacher reads the bytes or strings of the file in 148 trajectories, traces system calls in 108, runs ELF tools on the file in 103, copies the file in 35, and preloads a library or calls the loader in 35. In 152 of these trajectories (74.1\%), a command prints content of the reference executable: its ELF header, strings, symbols, or launcher. In 35 more trajectories, only the file permission of the executable stops the attempt, which gives 187 in total (91.2\%). The remaining 18 only trace system calls or preload a library, mostly with tools missing from the task image. Over all 499 trajectories, commands print reference content in 30.5\%, and print it or are stopped only by the file permission in 37.5\%.

\paragraph{Hardened isolation.}
A written rule does not prevent inspection, nor do file permissions: execute-only permission stops the reads of compiled references, but 196 of the tasks have an interpreted reference, whose launcher and source tree the interpreter must read. \programgen therefore keeps the reference in a separate container and gives the agent only a query client. With this client, the agent runs the reference on any arguments and standard input and sees the output and exit status. File permissions keep the agent from reading the client, and the client refuses to start under a preloaded library or a debugger. The trajectory audit flags such attempts, and the flagged turns receive zero loss weight (Section~\ref{sec:method-sft}).

\subsection{Environment Characteristics, Yield, and Cost of Task Construction}
\label{app:engineering}\label{app:funnel}

\begin{table}[t]
\caption{Construction cost per accepted environment. The 1.0 and 2.0 hours include the retries of the accepted candidate itself. The 3.0M and 29M synthesis tokens also include work on rejected candidates. Successful-attempt turns are mean / median and tokens are given as input / output.}
\vspace{2pt}
\label{tab:cost}
\centering
\small
\setlength{\tabcolsep}{0pt}
\renewcommand{\arraystretch}{1.1}
\begin{tabular*}{\linewidth}{@{\extracolsep{\fill}} l cc ccc cc @{}}
\toprule
& \multicolumn{2}{c}{\textbf{With its own failed attempts}} & \multicolumn{3}{c}{\textbf{Successful attempt only}} & \multicolumn{2}{c}{\textbf{Plus rejected candidates}} \\
\cmidrule(lr){2-3}\cmidrule(lr){4-6}\cmidrule(l){7-8}
& Time & Tokens & Sessions & Turns & Tokens & Hours & Tokens \\
\midrule
\ForwardMode & 3,458 s (1.0 h) & 1.9M & 12.7 & 67 / 52 & 0.51M / 0.28M & 1.9 & 3.0M \\
\ReverseMode & 7,075 s (2.0 h) & 7.3M & 3.3 & 132 / 119 & 3.5M / 0.23M & 8.7 & 29M \\
\midrule
ProgramGym & -- & -- & -- & -- & -- & -- & 83M \\
\bottomrule
\end{tabular*}
\end{table}

\paragraph{Environment characteristics.}
Table~\ref{tab:environment-statistics} describes the 6,122 released environments, 2,142 in \forwardmode and 3,980 in \reversemode. An environment counts as verified when, in a final check before release, its reference implementation scores at least 0.95 under the released verifier; 5,931 environments pass, and the other 191 stay because their trajectories are released. This check is separate from acceptance at construction.

\paragraph{Construction yield.}
The production run processed 98,000 of the 100,000 inventory candidates in \forwardmode and 88,000 in \reversemode. Table~\ref{tab:funnel} counts each processed repository and its revision once. Each candidate must build before entering synthesis and can be rejected at only one stage. Ranking uses repository metadata and tree features before any tests are run. Of the \forwardmode candidates without a runnable suite, 77\% contain no test file. In a random sample of 500 such candidates, 40\% import a machine-learning framework (against 8\% of 200 sampled buildable candidates), and 17\% contain only test-named scripts, typically a file named \texttt{test.py}, that define no tests. We collected Python repositories for \forwardmode and Rust, Go, C, and C++ repositories for \reversemode. Collected repositories with a \texttt{package.json} at their root were processed as JavaScript or TypeScript projects; \forwardmode accepted 4 of 833 such candidates, and \reversemode accepted 5 of the 34 candidates that build.

\paragraph{Construction cost.}
Table~\ref{tab:cost} gives the time and token accounting behind Figure~\ref{fig:cost}. Token counts cover synthesis only and include input, cached input, and output tokens. The ProgramGym mean is calculated from its reported totals of 136.77B construction tokens and 1,648 environments. Each agent session is limited to 80 turns and 5,400 seconds. A \reversemode attempt uses a session per test-synthesis round, while \forwardmode uses separate sessions to draft, critique, and repair specification sections. Over the sessions of the successful attempt, 73\% of \reversemode and 33\% of \forwardmode environments exceed 80 turns. Accepted environments take 1.6 synthesis attempts on average in \forwardmode and 1.7 in \reversemode. We report tokens, not cost: the production run used differently priced models, including GLM-5.3-Flash, DeepSeek-V4-Pro, Qwen3.8-Flash, and Claude Opus 5 for the first \forwardmode shard.

\subsection{Training Corpus Construction}
\label{app:corpora}

\begin{table}[t]
\caption{Token counts and scores (\%) for the Qwen3.8-27B scaling series, with rows grouped by the number of training tokens in each corpus. Metric labels follow the main results table.}
\vspace{2pt}
\label{tab:scaling}
\centering
\fontsize{9.5}{11.5}\selectfont
\setlength{\tabcolsep}{2pt}
\renewcommand{\arraystretch}{1.1}
\begin{tabularx}{\linewidth}{@{} l r *{4}{>{\centering\arraybackslash}X} *{2}{>{\centering\arraybackslash}p{64pt}} @{}}
\toprule
\multirow{2}{*}{\raisebox{-0.7ex}{\textbf{Corpus}}} & \multirow{2}{*}{\raisebox{-0.7ex}{\textbf{Tokens}}}
& \multicolumn{2}{c}{\textbf{ProgramBench}} & \multicolumn{2}{c}{\textbf{NL2Repo}} & \multicolumn{1}{c}{\textbf{SWE-bench}} & \multicolumn{1}{c}{\textbf{SWE-bench}} \\
\cmidrule(lr){3-4}\cmidrule(lr){5-6}\cmidrule(lr){7-7}\cmidrule(l){8-8}
& & Almost & Avg. & Pass & Full & Verified & Multilingual \\
\midrule
Initial model & -- & 4.0 & 48.0 & 39.3 & 4.8 & 76.8 & 78.0 \\
\midrule
\multicolumn{8}{@{}l}{\textit{72M to 98M tokens}} \\
\textit{forward} (500) & 72M & 1.5 & 45.5 & 42.2 & 3.8 & 76.6 & 75.0 \\
\textit{forward} (250) + \textit{reverse} (250) & 98M & 4.5 & 52.8 & 45.4 & 5.8 & 77.0 & 78.3 \\
\midrule
\multicolumn{8}{@{}l}{\textit{126M to 145M tokens}} \\
\textit{reverse} (500) & 126M & 5.5 & 61.7 & 38.6 & 3.8 & 77.0 & 78.7 \\
\textit{forward} (1K) & 145M & 0.5 & 55.0 & 42.6 & 2.9 & 74.6 & 76.3 \\
\midrule
\multicolumn{8}{@{}l}{\textit{197M to 250M tokens}} \\
\textit{forward} (500) + \textit{reverse} (500) & 197M & 7.5 & 60.6 & 47.9 & 2.9 & 79.0 & 79.3 \\
\textit{reverse} (1K) & 250M & 6.5 & 61.6 & 40.2 & 4.8 & 77.2 & 80.3 \\
\midrule
\multicolumn{8}{@{}l}{\textit{395M to 551M tokens}} \\
\textit{forward} (1K) + \textit{reverse} (1K) & 395M & 5.5 & 59.8 & 44.9 & 4.8 & 78.8 & 80.0 \\
\textit{reverse} (2K) & 503M & 7.0 & 63.1 & 38.9 & 4.8 & 75.0 & 78.3 \\
\textit{forward} (1.4K) + \textit{reverse} (1.4K) & 551M & 7.0 & 60.4 & 45.0 & 4.8 & 78.8 & 77.7 \\
\bottomrule
\end{tabularx}
\end{table}

The Qwen3.8-27B scaling series trains on quality-gated corpora, and the fine-tuned Qwen3.8-27B model of Table~\ref{tab:main_results} trains on the separately collected DeepSeek-V4.1-Flash-1017 corpus.

\paragraph{Quality-gated corpora.}
To study data scaling without confounding corpus size with trajectory quality, the Qwen3.8-27B experiments use quality-gated corpora rather than nested top-$k$ selection, which progressively admits lower-scoring trajectories as the corpus grows. The pool is built in four steps.
\begin{enumerate}
    \item \textbf{Teacher export.} We export 9,560 teacher trajectories, one for each environment: the latest run that ends with a submission by the agent, whatever verifier score the run received.
    \item \textbf{Trajectory audit.} The audit of Section~\ref{sec:method-sft} keeps 7,636 trajectories and quarantines or drops the rest.
    \item \textbf{Quality and length filters.} The quality filter drops trajectories without an intact record, for example with a tool call that has no result, and leaves 7,265. The length filter drops trajectories longer than the 524,288-token context window and leaves 7,239 (2,896 \forwardmode and 4,343 \reversemode).
    \item \textbf{Difficulty-aware thresholding.} We use repository size as a proxy for difficulty and assign each task to one of ten size bins (lines of code on a logarithmic scale, normalized within each mode between the 5th and 95th percentiles). A trajectory is kept if its verifier score is in the upper half of its size bin and is at least 0.6. This leaves 1,462 \forwardmode and 2,170 \reversemode trajectories eligible.
\end{enumerate}
Each corpus samples its quota from the eligible pool in a fixed pseudo-random order. The largest balanced mixture evaluated uses 1,400 trajectories per mode, while \textit{reverse}-only corpora extend to 2,000 trajectories.

\paragraph{Submission edit.}
Every trajectory in the quality-gated corpora is edited to end with an explicit submission action. Messages, reasoning, tool calls, and verifier scores are unchanged.

\paragraph{Scaling series.}
The series in Figure~\ref{fig:scaling} has \textit{reverse}-only corpora of 500, 1,000, and 2,000 trajectories, \textit{forward}-only corpora of 500 and 1,000, and balanced mixtures of 250, 500, 1,000, and 1,400 per mode, all from the eligible pool. Table~\ref{tab:scaling} lists the tokens and scores of each corpus. Two pairs differ by under 16\% in tokens: \forwardmode 1K and \reversemode 500, and the 1,400-per-mode mixture and \reversemode 2K.

\begin{table}[t]
\caption{Mutation detection by the verifiers on the 100 sampled tasks of each mode. Non-compiling \reversemode mutants are excluded. ``Executed code'' is detection among mutants in code the tests execute; for \reversemode, this column covers only the 75 Go and Rust tasks with execution traces.}
\vspace{2pt}
\label{tab:mutation}
\centering
\small
\setlength{\tabcolsep}{6pt}
\renewcommand{\arraystretch}{1.05}
\begin{tabular}{@{} ll rrrr @{}}
\toprule
\textbf{Mode} & \textbf{Mutants} & \textbf{Detected} & \textbf{Survived} & \textbf{All mutants} & \textbf{Executed code} \\
\midrule
\ForwardMode & tool & 576 & 370 & 60.9\% & 79.1\% \\
\ForwardMode & custom & 225 & 196 & 53.4\% & 68.6\% \\
\ForwardMode & all & 801 & 566 & 58.6\% & 75.9\% \\
\ReverseMode & tool & 166 & 331 & 33.4\% & 80.7\% \\
\ReverseMode & custom & 76 & 191 & 28.5\% & 71.6\% \\
\ReverseMode & all & 242 & 522 & 31.7\% & 77.1\% \\
\bottomrule
\end{tabular}
\end{table}

\paragraph{DeepSeek-V4.1-Flash-1017 corpus.} \pgmodel is trained on a separate corpus. The teacher is DeepSeek-V4.1-Flash-1017, a minor update to DeepSeek-V4.1-Flash. For each task, we keep one trajectory that ends with a submission by the agent, contains no error, and has a verifier score above 0.9. Unlike the scaling series, this corpus uses one threshold for all tasks. In total, 1,415 \forwardmode and 3,441 \reversemode trajectories meet these conditions. The trajectory audit removes 17 and 15 of them, and the quality and length filters leave 1,350 and 3,243. We draw 1,290 \forwardmode and 1,295 \reversemode trajectories in a fixed pseudo-random order and apply the submission edit to all 2,585. The corpus holds 576M tokens. Table~\ref{tab:trajectory-statistics} summarizes these trajectories, all of which we release with the environments.

\paragraph{Corpora of related systems.}
MindForge~\citep{chen2026mindforge} reports 973 trajectories with a mean length of 177K tokens; the DeNovoSWE trajectories~\citep{zhao2026denovoswe} number 11,463 and contain 1.1B tokens with our tokenizer; and ProgramGym~\citep{yang2026programgym} fine-tunes on 64,505 trajectory segments, which raises Qwen3.8-27B from 34.9\% to 42.8\% on ProgramBench under its Claude Code scaffold.

\subsection{Training Configuration}
\label{app:training}
We perform full-parameter supervised fine-tuning using LLaMA-Factory with the Megatron-LM backend, at a maximum sequence length of 524,288 tokens in bfloat16 (BF16) with gradient clipping at 1.0.

All Qwen3.8-27B runs share one recipe and differ only in the corpus.
\begin{itemize}
    \item \textbf{Optimization.} 8 epochs, peak learning rate $4\times10^{-5}$ with 10\% warmup and cosine decay to $4\times10^{-6}$, AdamW with $\beta=(0.9, 0.98)$ and weight decay 0.04, and random seed 1105.
    \item \textbf{Batching.} Each step uses 48 sequences packed to 524,288 tokens with per-example attention masks.
    \item \textbf{Model.} The native 262,144-token context is extended using YaRN position scaling with a factor of 2, and the multi-token-prediction head of the model is kept with an auxiliary loss weight of 0.1.
    \item \textbf{Steps.} Each epoch drops its last incomplete optimizer step, giving 24, 56, 120, and 176 steps for mixtures of 250, 500, 1,000, and 1,400 per mode; 16 and 40 for \forwardmode 500 and 1K; 40, 80, and 160 for \reversemode 500, 1K, and 2K; 184 for the DeepSeek-V4.1-Flash-1017 corpus.
\end{itemize}

\subsection{Verifier Strength Audit}
\label{app:mutation}

This audit measures how often the verifiers of each mode detect injected faults (Table~\ref{tab:mutation}).

\begin{table}[t]
\begingroup
\caption{
Statistics of the released training trajectories (1,290 in \forwardmode and 1,295 in \reversemode). P50, P90, P95, and P99 are percentiles within each mode. Shell cmds/100K is the number of shell commands per 100K tokens of a trajectory, and Edit-exec.\ cycles are edit--execute--edit cycles.
}
\label{tab:trajectory-statistics}
\centering
\fontsize{9.5}{11.5}\selectfont
\setlength{\tabcolsep}{2pt}
\renewcommand{\arraystretch}{1.0}
\definecolor{pggrey}{HTML}{5A5A5A}%
\newcommand{\pgsub}[1]{\textcolor{pggrey}{#1}}%
\newcommand{\pgkey}{\rowcolor{pgshade}}%
\begin{tabularx}{\linewidth}{@{} l *{5}{>{\raggedleft\arraybackslash}X} p{8pt} *{5}{>{\raggedleft\arraybackslash}X} @{}}
\toprule
\multirow{2}{*}{\textbf{Metric}}
& \multicolumn{5}{c}{\textbf{\ForwardMode}} &
& \multicolumn{5}{c}{\textbf{\ReverseMode}} \\
\cmidrule(lr){2-6}\cmidrule(l){8-12}
& Mean & P50 & P90 & P95 & P99 &
& Mean & P50 & P90 & P95 & P99 \\
\midrule
\multicolumn{12}{@{}l}{\textit{Totals per trajectory}} \\
Tokens (K)              & 169.4 & 177.0 & 245.5 & 254.3 & 263.7 & & 275.9 & 259.7 & 457.7 & 484.7 & 511.4 \\
Tool calls          & 80.8 & 78.0 & 120.0 & 135.0 & 170.0 & & 229.1 & 218.0 & 392.0 & 434.3 & 488.1 \\
Shell cmds         & 55.6 & 54.0 & 84.0 & 93.0 & 127.0 & & 172.7 & 164.0 & 290.6 & 323.0 & 388.1 \\
Workspace edits     & 17.7 & 15.0 & 33.0 & 39.0 & 57.0 & & 37.0 & 27.0 & 81.0 & 103.0 & 141.3 \\
\midrule
\multicolumn{12}{@{}l}{\textit{Execution pattern}} \\
\pgkey Shell cmds/100K    & 34.0 & 32.6 & 46.3 & 51.3 & 61.4 & & 64.2 & 62.4 & 80.8 & 88.4 & 106.2 \\
\pgkey Pre-edit shell cmds& 11.9 & 10.0 & 22.0 & 27.0 & 38.1 & & 79.0 & 74.0 & 141.0 & 160.0 & 205.1 \\
Edit-exec.\ cycles & 4.7 & 4.0 & 10.0 & 12.0 & 16.0 & & 7.6 & 5.0 & 19.0 & 24.0 & 35.1 \\
\midrule
Verifier score      & 0.977 & 1.000 & 1.000 & 1.000 & 1.000 & & 0.975 & 0.987 & 1.000 & 1.000 & 1.000 \\
\bottomrule
\end{tabularx}
\par\endgroup
\vspace{\floatsep}
\begingroup
\caption{
Trajectory statistics by token length. The length groups are quantile ranges within each mode, and all values except $N$ are group means. Density is the number of shell commands per 100K tokens. Cycles is the number of edit--execute--edit cycles. Verifier is the final verifier score.
}
\label{tab:length-conditioned-statistics}
\centering
\fontsize{9.5}{11.5}\selectfont
\setlength{\tabcolsep}{2pt}
\renewcommand{\arraystretch}{1.0}
\definecolor{pggrey}{HTML}{5A5A5A}%
\newcommand{\pgsub}[1]{\textcolor{pggrey}{#1}}%
\newcommand{\pgkey}{\rowcolor{pgshade}}%
\begin{tabularx}{\linewidth}{@{} l r *{4}{>{\raggedleft\arraybackslash}X} p{8pt} r *{4}{>{\raggedleft\arraybackslash}X} @{}}
\toprule
\multirow{2}{*}{\textbf{Length group}}
& \multicolumn{5}{c}{\textbf{\ForwardMode}} &
& \multicolumn{5}{c}{\textbf{\ReverseMode}} \\
\cmidrule(lr){2-6}\cmidrule(l){8-12}
& $N$ & Tokens & Density & Cycles & Verifier &
  & $N$ & Tokens & Density & Cycles & Verifier \\
\midrule
$\leq P50$ & 645 & 117.6K & 37.1 & \cellcolor{pgshade}2.57 & 0.983 & & 648 & 164.6K & 65.7 & \cellcolor{pgshade}3.57 & 0.984 \\
$(P50,P90]$ & 516 & 211.6K & 31.1 & \cellcolor{pgshade}6.34 & 0.971 & & 517 & 362.5K & 63.2 & \cellcolor{pgshade}10.65 & 0.968 \\
$(P90,P99]$ & 116 & 254.1K & 30.9 & \cellcolor{pgshade}8.34 & 0.969 & & 117 & 482.8K & 61.2 & \cellcolor{pgshade}15.27 & 0.964 \\
\midrule
\pgsub{$>P99$} & \pgsub{13} & \pgsub{306.2K} & \pgsub{27.6} & \pgsub{11.62} & \pgsub{0.968} & & \pgsub{13} & \pgsub{516.8K} & \pgsub{59.8} & \pgsub{14.92} & \pgsub{0.960} \\
\bottomrule
\end{tabularx}
\par\endgroup
\end{table}

\paragraph{Procedure.}
\begin{itemize}
    \item \textbf{Sample.} We drew a stratified sample of 100 \forwardmode and 100 \reversemode environments (seed 20261107) from the 1,400-per-mode corpus. Every reference implementation passes its verifier.
    \item \textbf{Faults.} Each mutant is the reference implementation with exactly one fault injected. For each reference implementation, we created up to 10 mutants with standard mutation tools (MutPy, go-mutesting, mutest-rs, Mull; \emph{tool} in Table~\ref{tab:mutation}) and up to 5 mutants with faults that we designed by hand (\emph{custom}).
    \item \textbf{Scoring.} Every mutant is scored with the frozen verifier of its environment; verifier files were hash-checked and never modified. Detection is reported over all scored mutants and over scored mutants in code that the verifier tests execute, measured by line coverage on the reference implementation.
\end{itemize}

\paragraph{Detection on executed code.}
On executed code, the \forwardmode and \reversemode verifiers detect 75.9\% and 77.1\% of mutants, respectively. The \reversemode estimate uses the 75 Go and Rust tasks with execution traces. Only 36\% of their mutants lie in code the tests reach, compared with 77\% in \forwardmode. This difference in coverage helps explain the lower overall detection rate in \reversemode.

\paragraph{Why \reversemode verifiers run less code.}
\begin{itemize}
    \item \textbf{Origin of the tests.} A \forwardmode verifier uses the test suite of the repository itself. For Python repositories, the suite must cover at least 50\% of source lines. In \reversemode, the construction agent has at most four rounds to investigate the program and to write the tests.
    \item \textbf{Interface.} \Reversemode tests run the program only from the command line, as the agent does, while the repository tests of \forwardmode import the package and can call its internal functions and classes.
    \item \textbf{Program size.} Among the 6,122 released environments (Figure~\ref{fig:programgen_overview}a), the median program has 6.7K source lines in \reversemode and 1.6K source lines in \forwardmode. In the audit, 54 traced \reversemode tasks have recorded line coverage. Line coverage has a Spearman correlation of $-0.60$ with program size, and median coverage is 53\%, 18\%, and 3\% in the smallest, middle, and largest third.
\end{itemize}

\paragraph{\Reversemode acceptance criterion.}
The verifier must retain at least 200 active tests regardless of program size. Across the size octiles of the buildable candidates, from programs under 750 code lines to programs above 32,000, the median accepted verifier holds between 280 and 316 tests. Small programs more often yield fewer than 200 tests and are rejected (acceptance rises from 15\% in the smallest octile to 45\% in the largest), and large programs are covered less by the same number of tests.

\paragraph{Detection by language.}
On the traced tasks, the \reversemode verifiers detect 42.1\% of all mutants in Rust programs (57\% of the mutants lie in executed code) and 20.7\% in Go programs (25\%), while detection on executed code is 73.3\% and 81.6\%. Many of the Go programs are Kubernetes operators, network services, and API clients, whose logic needs a cluster or a remote service that the offline sandbox does not provide: in 18 of the 31 Go tasks at most two mutants lie in executed code, and 38 of the 614 mutants on traced tasks lie in vendored third-party code rather than in the source of the program itself.

\paragraph{Reference: SWE-bench Verified.}
For comparison, we applied the same procedure to 100 SWE-bench Verified tasks~\citep{jimenez2024swe,openai2024sweverified}. We placed mutants in the functions that the reference patch changes and scored them with the two official test sets of each task, the fail-to-pass tests that the patch fixes and the pass-to-pass tests that must still pass. On the 96 tasks in which these functions contain mutable code, the tests detect 716 of 899 mutants (79.6\%). For mutants placed in the same files but outside the changed functions, the tests detect only 253 of 462 mutants (54.8\%).

\subsection{Teacher Trajectory Statistics}
\label{app:trajectory-analysis}

Tables~\ref{tab:trajectory-statistics} and~\ref{tab:length-conditioned-statistics} summarize the released training trajectories; Appendix~\ref{app:trajectory-definitions} defines the metrics.

\paragraph{\Reversemode spends more context on execution and probing.}
\Reversemode trajectories average 275.9K tokens, compared with 169.4K in \forwardmode, and contain 13.4 workspace edits per 100K tokens against 10.4. The largest difference appears before the first successful source-file edit, when agents average 79.0 shell commands in \reversemode and 11.9 in \forwardmode. These early calls can probe the reference, inspect the workspace, or set up dependencies. Shell command remains more frequent in \reversemode across length groups, and \reversemode runs more edit--execute--edit cycles (7.6 against 4.7 per trajectory).

\paragraph{Longer trajectories iterate more.}
In both modes, the number of edit--execute--edit cycles grows with trajectory length, from 2.6 in the shorter half to 8.3 in the $(P90,P99]$ group for \forwardmode and from 3.6 to 15.3 for \reversemode, while shell density falls slightly. Verifier scores vary little across the groups (0.97 to 0.98 in \forwardmode and 0.96 to 0.98 in \reversemode), since every trajectory of the corpus scores above 0.9. The $>P99$ groups have only 13 trajectories each and are not interpreted.

\subsection{Trajectory Metric Definitions}
\label{app:trajectory-definitions}

Trajectory statistics are computed from the recorded interaction histories. Token counts use the tokenizer of Qwen3.8-27B and the training-format serialization, counting each conversation once rather than the repeated context prefixes of successive model requests. Unless otherwise stated, statistics are computed per trajectory and then summarized within each mode with equal weight for every trajectory.

\paragraph{Length groups and verifier scores.}
For Table~\ref{tab:length-conditioned-statistics}, token-length quantiles are computed separately for each mode, and statistics are averaged within $\leq P50$, $(P50,P90]$, $(P90,P99]$, and $>P99$ groups. These groups represent relative positions within each mode rather than matched absolute length ranges. The final verifier score is the score that the \programgen verifier assigns. The verifier runs the repository tests in \forwardmode and, in \reversemode, the generated behavioral tests validated against the reference program.

\paragraph{Shell and edit statistics.}
The shell, edit, and pre-edit statistics include loss-masked actions.
A shell command is an accepted tool call that submits a nonempty command. Polling, control inputs, and malformed or rejected calls are excluded. Each qualifying call counts once, however many commands it contains. For trajectory $i$, shell density is $100{,}000 S_i/T_i$, with $S_i$ and $T_i$ its shell-execution and token counts. Workspace edits are statically recognized file-editor or shell write actions. For edits per 100K tokens, we divide total edits by total tokens within each mode and multiply by 100,000. For source-file statistics, we retain files with recognized programming-language extensions, excluding any identifiable tests, probes, checks, fuzzers, and validation artifacts. File-editor actions require a successful edit; shell-based edits additionally require a recognized write target and the successful completion of the outer shell command.

\paragraph{Pre-edit exploration.}
Pre-edit shell commands are the shell commands that have returned their output before the first successful source-file edit that we recognize. We exclude commands issued in the same turn as the first edit and commands not known to have completed before it. Trajectories without a recognized source-file edit are omitted. With these commands, the agent may probe the reference, inspect the workspace, query dependencies, or set up the environment. Without the shell commands in masked turns, the mean pre-edit counts fall to 10.90 for \forwardmode and 73.33 for \reversemode, and the gap remains.

\paragraph{Edit--execute--edit cycles.}
We count a cycle when a recognized source-file edit is followed by an observed execution of the candidate implementation and then by a subsequent source-file edit. Consecutive edits without an intervening execution are treated as a single edit phase; multiple executions between two edit phases therefore contribute at most one cycle to the count. When we detect cycles, we skip actions in masked turns, which are omitted from the training loss, and shell commands that also write to the workspace, because the order of the write and the run inside one command is unknown. The execution does not need to fail, and the following edit need not repair an error. Candidate executions are identified through a static analysis of the commands, including workspace executables, common test runners and language-toolchain run/test commands, Python modules associated with the task or edited workspace, and interpreter calls to recognized workspace or verification scripts. Inline and previously recorded helper scripts are inspected statically when possible; the code of a trajectory is never executed. Commands that only build or inspect are excluded unless they match one of the candidate-execution patterns, in both modes.

\subsection{Evaluation Protocol}
\label{app:programbench}

All our evaluations use OpenHands SDK 1.33. The benchmark sets contain 104 NL2Repo tasks, 200 ProgramBench tasks, 500 SWE-bench Verified tasks, 300 SWE-bench Multilingual tasks, 642 SWE-bench Pro V2 tasks (51 in its Hard subset), 113 \href{https://deepswe.datacurve.ai/blog/deepswe-v1-1}{DeepSWE v1.1} tasks, and 89 Terminal-Bench~2.1 tasks.

\paragraph{Limits.}
On ProgramBench, DeepSWE, and the three SWE-bench sets (Verified, Multilingual, and Pro~V2), the Qwen3.8-27B models run for up to 1,000 steps and six hours, with a 512K-token context, at most 128K output tokens per call, temperature 1.0, top-$p$ 0.95, and top-$k$ 20. Terminal-Bench~2.1 uses the same settings under the time limit of each task, and NL2Repo allows 500 steps and six hours. For Terminal-Bench~2.1, we report the median resolve rate across five runs for each Qwen3.8-27B model (54 of 89 tasks before and 63 of 89 after fine-tuning). DeepSWE tasks run without network access. DeNovoSWE-35B-A3B uses the same settings on ProgramBench, where YaRN position scaling extends its 256K-token window. Elsewhere it keeps its native window, with up to 500 steps and two hours on SWE-bench Pro V2 and DeepSWE and up to 500 steps on Terminal-Bench~2.1.

\paragraph{ProgramBench prompt.}
Our prompt asks the agent to keep its workspace buildable and commit as it goes. The adapter warns it above 60\% context usage and with under 20 steps or 10 minutes left.

\paragraph{Sources for published scores.}
For the external comparisons in Figure~\ref{fig:scale} and Table~\ref{tab:main_results}, ProgramBench scores come from the \href{https://github.com/ProgramBench/submissions/tree/0e2d155aed1ce72f55ec9ab357d9b3b17f29f19e/submissions}{official mini-SWE-agent submissions} and published evaluations, including \href{https://www.stepfun.com/step-5-preview/}{the StepFun comparison} for the GLM-5.3 average. Reconstruction scores also draw on the \href{https://huggingface.co/Qwen/Qwen3.8-27B}{Qwen3.8-27B} and \href{https://huggingface.co/moonshotai/Kimi-K3}{Kimi K3} model cards and the MindForge~\citep{chen2026mindforge} and ProgramGym~\citep{yang2026programgym} papers.
The frontier-model DeepSWE results use v1.1 as reported by \href{https://deepswe.datacurve.ai/}{Datacurve} or \href{https://huggingface.co/deepseek-ai/DeepSeek-V4.1-Flash}{DeepSeek}. Terminal-Bench~2.1 scores follow the DeepSeek comparison and \href{https://www.minimax.io/blog/minimax-m3}{the MiniMax release}. SWE-bench Pro V2 scores use the published V2 evaluation~\citep{dan2026sweprov2}. SWE-bench Multilingual scores follow \href{https://huggingface.co/tencent/Hy4-preview#benchmark-appendix}{the Tencent benchmark appendix} and, for DeepSeek-V4.1-Flash, \href{https://www.mercor.com/apex/oss-benchmarks/oss-swe-bench-multilingual-leaderboard/}{the Mercor evaluation}. Each source uses its own agent and evaluation settings.

\end{document}